\documentclass{article}

\usepackage[english]{babel}

\usepackage[letterpaper,top=2cm,bottom=2cm,left=3cm,right=3cm,marginparwidth=1.75cm]{geometry}

\usepackage{amsmath}
\usepackage{amssymb} 
\usepackage{graphicx}
\usepackage{upgreek}
\usepackage{bm}
\usepackage{booktabs}
\usepackage[colorlinks=true, allcolors=blue]{hyperref}
\usepackage{placeins}

\title{Optimized Prestress for Stiffness Adjustment of Compliant Mechanisms and Flexure Hinges Under Large Deformations – Part I: Active Prestressing Elements}

\author{Stephanie Seltmann and Alexander Hasse}

\begin{document}
\maketitle

\begin{abstract}
Compliant mechanisms and flexure hinges generate controlled motions through elastic deformation. Their stiffness is determined by their geometry and material, so that a restoring force counteracts every motion. Prestressing elements allow this stiffness to be tailored to a prescribed profile over a given deformation range. In this paper, the positions and prestressing forces of prestressing elements, modeled as truss elements, are optimized to adjust the stiffness of a compliant mechanism under large deformations. The prestressing forces are determined at support points distributed over the deformation range. They are coupled through a function of the change in length of the respective prestressing element. The method accounts for geometric and material nonlinearity and is formulated as a mixed-integer linear optimization problem for active prestressing elements, which are modeled either as idealized pneumatic muscles or as actuators without intrinsic stiffness. The approach is demonstrated on a cartwheel hinge and a compliant translational joint, whose stiffness along the motion is to be halved. For the cartwheel hinge, three prestressing elements achieve the target stiffness for both actuator types; for the translational joint, two prestressing elements suffice. In all cases, the prestressing forces follow continuous coupling functions. A verification with commercial finite element software approximately confirms the stiffness reduction. The study is theoretical: it demonstrates the feasibility of the approach but does not address the practical realization of the actuators.
\end{abstract}


\section{Introduction}

Prestressing can change the stiffness of a structure without modifying its geometry or material. This is of particular interest for compliant mechanisms (CMs), which transmit motion through elastic deformation rather than through conventional joints \cite{Howell2001b}. Owing to their typically monolithic construction, CMs operate without friction, backlash, wear, or lubrication \cite{Troeger1962,Sevak1975,Howell1994} and are therefore used, for example, in soft robotics, medical technology, and microelectromechanical systems (MEMS) \cite{Hasse2020,Kota2005,Kota1999}. A special type of CM is the flexure hinge (also called solid-state hinge), which replaces a conventional hinge with one or more degrees of freedom (DoFs) by the elastic deformation of a usually locally constrained compliant region \cite{Campanile2022}; the following considerations apply to both. However, the elastic operating principle means that every motion is counteracted by a restoring force whose stiffness is determined by geometry and material and is therefore fixed once the CM has been manufactured.

This fixed stiffness limits many applications that require adjustable stiffness. If the stiffness with which the CM resists its desired deformation is reduced or completely compensated for, actuators no longer have to work against the elastic restoring force \cite{Hoetmer2010}, which—for example—enables smaller actuators and lower energy consumption in positioning systems \cite{Bilancia2020a,Merriam2015}.
If, on the other hand, the restoring force remains constant across the deformation range, the load on the object acted upon by the CM is reduced \cite{Wang2018b}.
Furthermore, if the stiffness can be adjusted during operation, a CM can switch between soft and stiff behavior—for example, to yield safely when interacting with humans while remaining precise during positioning \cite{Bicchi2004}.

Numerous approaches have been proposed for adjusting the stiffness of elastic structures \cite{Ham2009b, DeLaat2016, Wolf2016, Manti2016}. These range from changes in geometry—such as the effective length or cross-section \cite{DeLaat2016}—to materials with variable properties, as used primarily in soft robotics \cite{Manti2016}, and mechanical solutions in which the preload of spring elements is adjusted \cite{Ham2009b, Wolf2016}. Another option is to preload the structure itself. Internal forces thereby alter its initial stress stiffness, with tensile forces generally having a stiffening effect and compressive forces having a softening effect. This effect is utilized, among other things, in cable systems, pneumatic domes, and tensegrity structures, which derive their stiffness solely from the prestress \cite{Pellegrino1990}.

The stiffness of CMs can be adjusted in the same way. This paper considers only prestress levels below the critical buckling load, in contrast to approaches that utilize buckling and post-buckling behavior, such as pre-buckled elements for stiffness compensation \cite{Hoetmer2010, Bilancia2020a}. The prestress is applied by actuators, so that the stiffness can be adjusted even during operation. In principle, any desired stiffness could also be emulated by an actuator that drives the motion of the CM directly and whose force is controlled as a function of the displacement. Here, the actuators instead modify a parameter of the CM, namely the stiffness of its load-carrying structure \cite{Nitzsche2012a,Nowak2021}. The stiffness change is thus distributed over the structure, so that the stiffness against undesired deformations can be maintained as well.

Active prestressing has already been used in various forms to adjust stiffness, for example through piezoelectric, thermal, or electrostatically induced stresses in microsystems \cite{DeLaat2016}, through adjustable spring prestress in actuators with adjustable compliance \cite{Ham2009b}, through adjustable prestressing forces in parallel guides \cite{Zhao2017}, or through axial prestress of torsion-capable profiles \cite{AmoozandehNobaveh2024}. In these works, the number, position, and direction of action of the prestressing elements (PEs) are chosen by the designer, usually based on intuition or experience for a specific CM, while during operation only the magnitude of the prestress is adjusted.

\begin{figure}[htbp]
  \centering
  \includegraphics[width=1.0\textwidth]{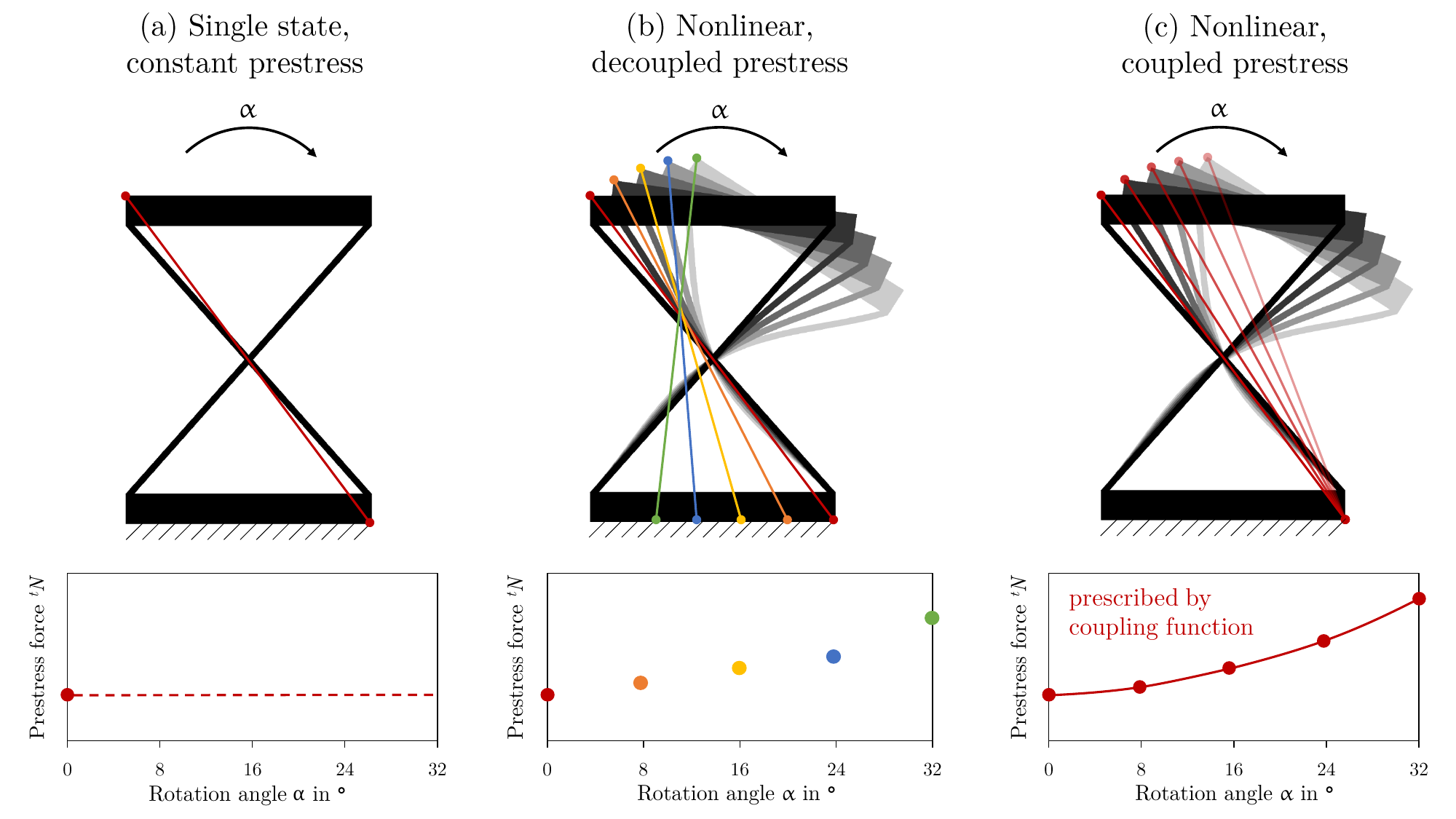}
  \caption{Comparison of approaches to stiffness adjustment through prestress, using a cartwheel hinge as an example}
  \label{fig1}
\end{figure}

An approach in which the number and location of the PEs are also systematically determined is presented in \cite{Mauser2020,Mauser2022}: From a set of candidate PEs, both the PEs and their prestressing forces are determined through optimization in such a way that specified stiffnesses of the CM are achieved. This approach assumes small deformations and strains and optimizes the prestress only for the undeformed state (see Figure~\ref{fig1}(a)). However, many CMs undergo large deformations, causing their stiffness behavior to change significantly across the deformation range.

In \cite{Seltmann2025a}, this approach was extended to large deformations by optimizing the prestress separately for several deformation states of a flexure hinge (see Figure~\ref{fig1}(b)). Since each state is optimized independently, both the selected PEs and their prestressing forces can differ between neighboring states. Such a solution cannot be realized by a fixed set of actuators that follow continuous force curves over the entire motion. In addition, the previous optimization formulations \cite{Mauser2020,Mauser2022,Seltmann2025a} do not explicitly limit the number of PEs, so a small number of actuators is not guaranteed. Moreover, the modeling in \cite{Seltmann2025a} is simplified in two respects that are revised in the present work: the PEs are described by their stresses rather than directly by their prestressing forces and a stiffness derived from the actuator characteristic, so that actuators without intrinsic stiffness are not represented consistently; and the reduction of the external load required to hold the prestressed CM in the same deformation state is not taken into account.

To the best of the authors' knowledge, no method has been reported so far that determines the PEs of a CM systematically for a large deformation range such that they can be realized by a small number of actuators with continuous force curves. This work closes this gap. The number, positions, and prestressing forces of the PEs are optimized over a large deformation range, taking geometric and material nonlinearity into account. The prestressing forces at the support points, i.e., the deformation states considered, are coupled via a function of the change in length of each PE, so that each actuator follows a continuous force curve (see Figure~\ref{fig1}(c)). By a suitable linearization, the problem is formulated as a mixed-integer linear optimization problem in which the number of PEs is limited explicitly. The stiffness along the motion is adjusted, while the stiffness against undesired deformations is maintained. Idealized pneumatic muscles and actuators without intrinsic stiffness are considered as PEs. This work should be understood as a theoretical study demonstrating the feasibility of the approach; detailed modeling of real actuators is not included.

\FloatBarrier
\section{Analysis of Compliant Mechanisms}
\label{sec:analysis}
 
\subsection{Deformation Behavior of Compliant Mechanisms}
\label{sec:kinematics}
 
In order to specifically adjust the stiffness of a CM through prestressing, its desired deformations must first be known. In conventional mechanisms, the motions are uniquely determined by joints; in CMs, however, this is not the case. The following section therefore begins by highlighting the differences between these two types of mechanisms.

Conventional mechanisms are typically modeled as systems of rigid links connected by ideal joints. This allows the kinematics to be determined purely geometrically. Since there are no elastic deformations, the kinematics are independent of the external forces acting on the conventional mechanism and are therefore uniquely defined.
 
Since CMs generate their motion through elastic deformations, their deformation depends on the forces acting on them. Therefore, there are no kinematics in the classical sense that can be determined purely geometrically. While an idealized conventional mechanism allows only motions consistent with its kinematics, a CM can, in principle, be deformed in any way by applying appropriate forces. However, the forces required for this vary considerably: CMs are designed to preferentially allow certain deformations, the desired deformations, meaning they oppose these with low stiffness and all other deformations with high stiffness. The set of deformations that are countered by only low stiffness is referred to as the natural kinematics of the CM \cite{Campanile2022}. It forms a manifold of dimension $m$, where $m$ denotes the pseudo-mobility, which is comparable to the mobility of conventional mechanisms \cite{Seltmann2023b, Hasse2009}. Deviations from the natural kinematics are caused by so-called transverse loads \cite{Campanile2022} and are referred to as undesired deformations. In an idealized conventional mechanism, however, no restoring forces oppose the motions along the kinematics, and undesired deformations do not occur due to the rigid-body assumption.

To ensure that a CM works reliably even under the external loads encountered in practice, undesired deformations must remain small. One measure of this is precision, which describes how sensitive the deformation of a CM is to transverse loads. A complete evaluation requires consideration of all transverse loads that may act on the CM \cite{Campanile2022}. CMs with selective compliance, which were co-developed by the authors, are specifically designed to minimize sensitivity to transverse loads \cite{Kirmse2021, Hasse2009}.

The deformation behavior to be determined thus encompasses natural kinematics and precision. For small deformations, both can be determined using the modal approach described in \cite{Campanile2022}, which was extended in \cite{Seltmann2025b} to account for geometric (large deformations) and material (large strains) nonlinearities and is summarized below. The natural kinematics provide an idealized, load-independent deformation of the CM, which serves as a reference for prestress optimization.
 
\subsection{Eigenbehavior of Compliant Mechanisms}
\label{sec:eigenbehavior}
 
Since CMs achieve their deformation through elastic distortion, they must be modeled as continua. Theoretically, they possess an infinite number of structural DoFs. For finite element analysis (FE analysis), they are discretized, with the boundary conditions suppressing global rigid-body motions. The number of remaining DoFs is denoted by $p$. The nodal displacements are summarized in the vector $\mathbf{u}\in\mathbb{R}^p$. Static equilibrium in a deformed state requires that the internal forces $\mathbf{f}_\mathrm{int}$ balance the external loads $\mathbf{r}$. Due to geometric and material nonlinearities, the internal forces—and thus the stiffness matrix of the CM $\mathbf{K}(\mathbf{u})$—depend on the deformation. Therefore, the equilibrium equations are linearized at selected deformation states $^t\mathbf{u}$. The resulting tangent stiffness matrices $^t\mathbf{K}=\mathbf{K}(^t\mathbf{u})$ describe the local deformation behavior in these states, in which static equilibrium holds. The left superscript $^t[*]$ denotes all quantities associated with the deformation state $^t\mathbf{u}$; quantities without it are independent of deformation. 

Using $^t\mathbf{K}$, the subsequent deformation starting from the deformation state $^t\mathbf{u}$ can be estimated from the linearized relationship
\begin{equation}
    \label{eq:incremental}
    ^t\mathbf{K}~\Delta\mathbf{u} \approx \Delta\mathbf{r}.
\end{equation}
 
To determine which deformations of the CM, originating from $^t\mathbf{u}$, are counteracted by low stiffness and which by high stiffness, the eigenbehavior of the tangent stiffness matrix is analyzed. To this end, the standard eigenvalue problem
\begin{equation}
    \label{eq:Eigenproblem}
    ^{t}\mathbf{K}~{^{t}\bm{\upchi}}={^{t}\uplambda}~{^{t}\bm{\upchi}}
\end{equation}
is solved. Equation~\eqref{eq:Eigenproblem} yields $p$ eigenvalues $^{t}\uplambda_i$, arranged in ascending order, along with the corresponding eigenmodes $^{t}\bm{\upchi}_i,\;i=1\ldots p$. The eigenmodes are normalized such that
\begin{equation}
    \label{eq:normalization}
    ^t\bm{\upchi}_i^\mathrm{T}~{^t\bm{\upchi}}_i=1, \quad i=1\ldots p
\end{equation}
holds. Under the assumption of conservative loading made below, $^t\mathbf{K}$ is symmetric, which is why the eigenmodes are orthogonal.

The first $m$ eigenmodes $^{t}\bm{\upchi}_{1},\ldots,{^{t}\bm{\upchi}_{m}}$ are referred to as kinematic eigenmodes, and the remaining $p-m$ eigenmodes $^{t}\bm{\upchi}_{m+1},\ldots,{^{t}\bm{\upchi}_{p}}$, as parasitic eigenmodes. Taking Eq.~\eqref{eq:normalization} into account, the primary stiffnesses $^{t}K_{\mathrm{p}i}$ and the secondary stiffness $^{t}K_\mathrm{s}$ are defined for each deformation state as
\begin{align}
    \label{eq:primary_stiffness}
    ^{t}K_{\mathrm{p}i}&={^{t}\uplambda_{i}}={^{t}\bm{\upchi}}_{i}^\mathrm{T}~{^t\mathbf{K}}~{^{t}\bm{\upchi}}_{i},\quad i=1\ldots m,\\
    \label{eq:secondary_stiffness}
    ^{t}K_\mathrm{s}&={^{t}\uplambda_{m+1}}={^{t}\bm{\upchi}_{m+1}^\mathrm{T}}~{^t\mathbf{K}}~{^{t}\bm{\upchi}_{m+1}}.
\end{align}
The primary stiffnesses are the eigenvalues associated with the kinematic eigenmodes, and the secondary stiffness is the eigenvalue of the first parasitic eigenmode. For $m=1$, there is a single primary stiffness $^tK_\mathrm{p}={^t\uplambda_1}$, and the secondary stiffness corresponds to the second eigenvalue, $^tK_\mathrm{s}={^t\uplambda_2}$.
 
The eigenmodes represent the linearized deformations through which the CM can further deform from $^t\mathbf{u}$, and the eigenvalues represent the stiffnesses that counteract these deformations. The greater the ratio of secondary to primary stiffness, the stronger the tendency of the CM to deform further along the kinematic eigenmodes, since these deformations are counteracted by comparatively low stiffness. High precision is achieved when the deformation in the respective state consists predominantly of the kinematic eigenmodes; this is the case with small primary stiffnesses and a large secondary stiffness. A measure of this is selectivity, defined as the ratio of secondary stiffness to the largest primary stiffness \cite{Kirmse2021}:
\begin{equation}
    \label{eq:selectivity}
    ^tS=\frac{^tK_\mathrm{s}}{^tK_{\mathrm{p}m}}=\frac{^t\uplambda_{m+1}}{^t\uplambda_{m}}.
\end{equation}

\subsection{Determination of the Natural Kinematics}
\label{sec:natural_kinematics}
 
The following considerations are limited to CMs with $m=1$, whose natural kinematics form a curve in the space of $p$ DoFs. They can be approximated by gradually deforming the CM along its kinematic eigenmode, starting from the undeformed state. The undeformed state $^0\mathbf{u}=\mathbf{0}$ is the only point on the natural kinematics known in advance. At this point, the tangent stiffness matrix is computed and the eigenvalue problem~\eqref{eq:Eigenproblem} is solved to obtain the kinematic eigenmode $^0\bm{\upchi}_1$. The next point on the natural kinematics is obtained by applying a small increment along this eigenmode; subsequently, the tangent stiffness matrix and the kinematic eigenmode are recalculated at the next point:
\begin{align}
    \label{eq:natural_kinematics}
    ^{0}\mathbf{u}&=\mathbf{0},\\
    ^{t}\mathbf{u}&={^{t-1}\mathbf{u}}+\upalpha_\mathrm{i}~{^{t-1}\bm{\upchi}}_{1},\quad
    {^t\mathbf{K}}=\mathbf{K}(^t\mathbf{u}),\quad t=1\ldots n_\mathrm{s}-1.\nonumber
\end{align}
Here, $n_\mathrm{s}$ denotes the number of calculated points on the natural kinematics, and the increment parameter $\upalpha_\mathrm{i}$ must be chosen small enough to ensure sufficient accuracy. The value of $n_\mathrm{s}$ is then chosen such that the resulting total deformation covers the prescribed deformation range.
 
Since eigenmodes are determined only up to their sign, the sign of $^{t}\bm{\upchi}_1$ must be chosen consistently. The sign of $^{0}\bm{\upchi}_1$ determines the direction in which the natural kinematics are traversed. For all other points, the sign is chosen such that consecutive eigenmodes point in the same direction, i.e., $^{t}\bm{\upchi}_1^\mathrm{T}~{^{t-1}\bm{\upchi}_1}>0$. To follow the natural kinematics in the opposite direction, $\upalpha_\mathrm{i}$ is replaced by $-\upalpha_\mathrm{i}$.
 
The resulting discrete points $^t\mathbf{u}$, $t=0\ldots n_\mathrm{s}-1$, form the natural kinematics of the CM. Together with the tangent stiffness matrices $^t\mathbf{K}$, they provide the primary and secondary stiffnesses as well as the selectivity over the entire determined deformation range. For the optimization, selected states $^t\mathbf{u}$ of the natural kinematics are used as support points; from Section~\ref{sec:modeling} onward, $t=0\ldots n_\mathrm{t}-1$ numbers only these support points.
\section{Modeling of the Prestressed Compliant Mechanism}
\label{sec:modeling}

\subsection{Compliant Structure}
\label{sec:compliant_structure}
 
The internal forces $\mathbf{f}_\mathrm{int}$ and tangent stiffness matrices $^t\mathbf{K}$ introduced in Section~\ref{sec:eigenbehavior} are calculated for the CM using the nonlinear finite element method (FEM). Since $^t\mathbf{K}$ denotes the stiffness matrix of the prestressed CM in Section~\ref{sec:prestressed_system}, quantities of the unprestressed CM, including its eigenvalues $^t\uplambda_{\mathrm{CM},i}$ and the external loads $^t\mathbf{r}_\mathrm{CM}$, are denoted by the index CM in the following. To calculate them, the equation at the support point $^t\mathbf{u}$, expressed by the principle of virtual work, is linearized using a Taylor series expansion \cite{Bathe2002}. The total Lagrangian formulation is used, in which all quantities refer to the undeformed initial configuration. Quantities of a single finite element are denoted by the index $e$. For an element $e$, the tangent stiffness matrix $^t\mathbf{K}_{\mathrm{CM},e}$ and the internal force vector $^t\mathbf{f}_{\mathrm{CM},e}$ are given by
\begin{equation}
    \label{eq:K_CM}
    ^t\mathbf{K}_{\mathrm{CM},e}={^t\mathbf{K}_{\mathrm{m,CM},e}}+{^t\mathbf{K}_{\upsigma,\mathrm{CM},e}}
    =\int_{V_e}{^t\mathbf{B}^{\mathrm{T}}_{\mathrm{L},e}}\,{^t\mathbf{C}_e}\,{^t\mathbf{B}_{\mathrm{L},e}}\,\mathrm{d}V_e
    +\int_{V_e}{\mathbf{B}^{\mathrm{T}}_{\mathrm{NL},e}}\,{^t\mathbf{S}_e}\,{\mathbf{B}_{\mathrm{NL},e}}\,\mathrm{d}V_e,
\end{equation}
\begin{equation}
    \label{eq:f_CM}
    ^t\mathbf{f}_{\mathrm{CM},e}=\int_{V_e}{^t\mathbf{B}^{\mathrm{T}}_{\mathrm{L},e}}\,{^t\hat{\mathbf{S}}_e}\,\mathrm{d}V_e,
\end{equation}
where $V_e$ is the volume of the element in its undeformed state.
 
The two terms in Eq.~\eqref{eq:K_CM} result from the linear and nonlinear components of the incremental strains, as described in \cite{Bathe2002}. The first term contains the material law and is referred to below as the material stiffness matrix $^t\mathbf{K}_{\mathrm{m,CM},e}$. The second term contains the current stresses and is denoted as the initial stress stiffness matrix $^t\mathbf{K}_{\upsigma,\mathrm{CM},e}$. In the total Lagrangian formulation, the strain-displacement matrix ${^t\mathbf{B}_{\mathrm{L},e}}$ depends on $^t\mathbf{u}$ and thus captures the effects of large displacements and rotations (geometric nonlinearity), whereas ${\mathbf{B}_{\mathrm{NL}, e}}$ contains derivatives of the shape functions with respect to the initial coordinates and is therefore constant \cite{Bathe2002}. Consequently, the initial stress stiffness matrix depends on the deformation only via the stresses. ${^t\mathbf{S}_e}$ and ${^t\hat{\mathbf{S}}_e}$ contain the components of the second Piola--Kirchhoff stress tensor in matrix and vector form, respectively. The elasticity matrix ${^t\mathbf{C}_e}$ depends on the deformation when material nonlinearity is taken into account. Stresses and the elasticity matrix are determined by the constitutive law.

Since large local strains can occur in CMs, the isotropic, hyperelastic material is modeled using a compressible neo-Hookean material law (material nonlinearity). Among the various formulations of its strain energy function, the formulation from \cite{Simo1998a} is used:
\begin{equation}
    \label{eq:strain_energy}
    ^t\uppsi=\frac{\uplambda_\mathrm{M}}{4}\left({^tJ^2}-1\right)-\left(\frac{\uplambda_\mathrm{M}}{2}+\upmu_\mathrm{M}\right)\ln \left({^tJ}\right)+\frac{\upmu_\mathrm{M}}{2}\left({^tC_{kk}}-3\right).
\end{equation}
Here, $\uplambda_\mathrm{M}$ and $\upmu_\mathrm{M}$ are the Lamé constants, $^tC_{ij}$ is the right Cauchy--Green deformation tensor, $^tC_{kk}$ is the trace of $^tC_{ij}$, $^tJ^2$ is the determinant of $^tC_{ij}$, and $^tJ$ is the determinant of the deformation gradient. Unlike other formulations of the compressible neo-Hookean material law, this formulation allows the required quantities for the plane stress state—which is assumed below—to be calculated directly \cite{Campello2003}. The derivation of the second Piola--Kirchhoff stress tensor and the elasticity tensor from the strain energy function~\eqref{eq:strain_energy} for the plane stress state can be found in \cite{daSilva2020}. Both are converted using Voigt notation into the vector ${^t\hat{\mathbf{S}}_e}$ and the matrices ${^t\mathbf{S}_e}$ and ${^t\mathbf{C}_e}$.

The prestressing forces act as additional loads on the compliant structure. They cause it to deform further by $^t\Delta\mathbf{u}$ at the support point $^t\mathbf{u}$, thereby modifying the stresses and, consequently, the initial stress stiffness matrix. For small $^t\Delta\mathbf{u}$, this dependence can be linearized. The starting point for each element $e$ is a first-order Taylor series expansion of $\mathbf{K}_{\upsigma,\mathrm{CM},e}$ at the support point:

\begin{equation}
    \label{eq:Taylor_Ksigma}
    \mathbf{K}_{\upsigma,\mathrm{CM},e}({^t\mathbf{u}_e}+{^t\Delta\mathbf{u}_e})
    \approx\mathbf{K}_{\upsigma,\mathrm{CM},e}({^t\mathbf{u}_e})
    +\underbrace{\frac{\partial\mathbf{K}_{\upsigma,\mathrm{CM},e}}{\partial\mathbf{u}_e}\bigg|_{^t\mathbf{u}_e}{^t\Delta\mathbf{u}_e}}_{^t\Delta\mathbf{K}_{\upsigma,\mathrm{CM},e}}.
\end{equation}

Here, $^t\Delta\mathbf{u}_e$ contains the entries of $^t\Delta\mathbf{u}$ corresponding to element $e$, and $^t\Delta\mathbf{K}_{\upsigma,\mathrm{CM},e}$ is the required change in the initial stress stiffness matrix. Since ${\mathbf{B}_{\mathrm{NL},e}}$ is constant, only the second Piola--Kirchhoff stress tensor needs to be differentiated. Its increment is, in vector form

\begin{equation}
    \label{eq:deltaS_def}
    {^t\updelta\hat{\mathbf{S}}_e}=\frac{\partial\,{\hat{\mathbf{S}}_e}}{\partial\mathbf{u}_e}\bigg|_{^t\mathbf{u}_e}\,{^t\Delta\mathbf{u}_e}.
\end{equation}

For nonlinear materials, the stress depends on the displacements via the Green--Lagrange strain vector $\hat{\mathbf{E}}_e$ in Voigt notation, so that the derivative is calculated using the chain rule:

\begin{equation}
    \label{eq:chain_rule}
    \frac{\partial\,{\hat{\mathbf{S}}_e}}{\partial\mathbf{u}_e}
    =\frac{\partial\,{\hat{\mathbf{S}}_e}}{\partial\,{\hat{\mathbf{E}}_e}}\;
     \frac{\partial\,{\hat{\mathbf{E}}_e}}{\partial\mathbf{u}_e}.
\end{equation}

The first factor is the tangent elasticity matrix ${^t\mathbf{C}_e}$, and the second is the strain-displacement matrix ${^t\mathbf{B}_{\mathrm{L},e}}$ \cite{Bathe2002}, each evaluated at the support point:

\begin{equation}
    \label{eq:chain_rule_terms}
    \frac{\partial\,{\hat{\mathbf{S}}_e}}{\partial\,{\hat{\mathbf{E}}_e}}\bigg|_{^t\mathbf{u}_e}={^t\mathbf{C}_e},
    \qquad
    \frac{\partial\,{\hat{\mathbf{E}}_e}}{\partial\mathbf{u}_e}\bigg|_{^t\mathbf{u}_e}={^t\mathbf{B}_{\mathrm{L},e}}
    \qquad\Rightarrow\qquad
    {^t\updelta\hat{\mathbf{S}}_e}={^t\mathbf{C}_e}\;{^t\mathbf{B}_{\mathrm{L},e}}\;{^t\Delta\mathbf{u}_e}.
\end{equation}

Since the stress increment ${^t\updelta\hat{\mathbf{S}}_e}$ is in vector form, whereas the initial stress stiffness matrix requires the stresses in matrix form, it is arranged using the rearrangement operator $\mathcal{S}(\cdot)$ according to the same scheme by which ${^t\mathbf{S}_e}=\mathcal{S}({^t\hat{\mathbf{S}}_e})$ is derived from ${^t\hat{\mathbf{S}}_e}$. For any vector $\hat{\mathbf{a}}=[a_{11},\,a_{22},\,a_{12}]^\mathrm{T}$, the following holds
\begin{equation}
    \label{eq:S_operator}
    \mathcal{S}(\hat{\mathbf{a}})=
    \begin{bmatrix}
        a_{11} & a_{12} & 0 & 0\\
        a_{12} & a_{22} & 0 & 0\\
        0 & 0 & a_{11} & a_{12}\\
        0 & 0 & a_{12} & a_{22}
    \end{bmatrix}.
\end{equation}
The initial stress stiffness matrix, linearized at the support point $^t\mathbf{u}$, is thus given by the following expression in terms of the additional deformation $^t\Delta\mathbf{u}_e$:
\begin{equation}
    \label{eq:Ksigma_lin}
    ^t\mathbf{K}^{\mathrm{lin}}_{\upsigma,\mathrm{CM},e}\!\left({^t\Delta\mathbf{u}_e}\right)
    ={^t\mathbf{K}_{\upsigma,\mathrm{CM},e}}
    +\int_{V_e}{\mathbf{B}^{\mathrm{T}}_{\mathrm{NL},e}}\;
    \mathcal{S}\!\left({^t\mathbf{C}_e}\;{^t\mathbf{B}_{\mathrm{L},e}}\;{^t\Delta\mathbf{u}_e}\right)\;
    {\mathbf{B}_{\mathrm{NL},e}}\;\mathrm{d}V_e.
\end{equation}
 
The CM is discretized using eight-node quadrilateral serendipity elements with quadratic shape functions and thickness $s_\mathrm{E}$, using full ($3\times3$) Gaussian integration.
 
\subsection{Prestressing Elements}
\label{sec:prestressing_elements}
 
The prestress is applied to the CM by active PEs, which are modeled as two-node truss elements in the total Lagrangian formulation according to \cite{Bathe2002}. Quantities of a single PE are denoted by the index $j$. The local coordinates of PE $j$ are chosen such that the element axis in the undeformed state coincides with the local $x$-axis. The initial length and the current length of the PE are given by the positions $\mathbf{P}_a$ and $\mathbf{P}_b$ of its two nodes in the undeformed state and at support point $t$, $^t\mathbf{P}_a={^0\mathbf{P}_a}+{^t\mathbf{u}_a}$, with the displacement $^t\mathbf{u}_a$ of node $a$, and analogously for node $b$:
\begin{equation}
    \label{eq:Delta_L}
    ^0L_j = \left\Vert {^0\mathbf{P}_b} - {^0\mathbf{P}_a} \right\Vert, \qquad
    ^tL_j = \left\Vert {^t\mathbf{P}_b} - {^t\mathbf{P}_a} \right\Vert = {^0L_j} + {^t\Delta L_j}.
\end{equation}
The transformation between the local and the global coordinate system is described by the rotation matrix
\begin{equation}
    \label{eq:T_rot}
    \mathbf{T}_j=
    \begin{bmatrix}
        \cos\upzeta_j & \sin\upzeta_j & 0 & 0\\
        -\sin\upzeta_j & \cos\upzeta_j & 0 & 0\\
        0 & 0 & \cos\upzeta_j & \sin\upzeta_j\\
        0 & 0 & -\sin\upzeta_j & \cos\upzeta_j
    \end{bmatrix},
\end{equation}
where $\upzeta_j$ is the angle between the element axis in the undeformed state and the global $x$-axis. The tangent stiffness matrix and the internal force vector of the PE in the global coordinate system are thus
\begin{equation}
    \label{eq:K_PE_Bathe}
    \begin{split}
    ^t\mathbf{K}_{\mathrm{PE},j}
    &= \underbrace{C_{1111,j}\,\frac{\left({^tL_j}\right)^2}{\left({^0L_j}\right)^3}\,{^0A_j}\,\mathbf{T}_j^\mathrm{T}\,{^t\mathbf{D}_j}\,\mathbf{T}_j}_{^t\mathbf{K}_{\mathrm{m,PE},j}}
    +\underbrace{\frac{^0A_j}{^0L_j}\,{^tS_{11,j}}\,\mathbf{T}_j^\mathrm{T}\,\mathbf{G}\,\mathbf{T}_j}_{^t\mathbf{K}_{\upsigma\mathrm{,PE},j}},
    \\
    ^t\mathbf{f}_{\mathrm{PE},j}&={^tS_{11,j}}\,{^0A_j}\,\frac{^tL_j}{^0L_j}\,\mathbf{T}_j^\mathrm{T}
    \begin{bmatrix}
        -\cos{^t\uptheta_j}\\ -\sin{^t\uptheta_j}\\ \cos{^t\uptheta_j}\\ \sin{^t\uptheta_j}
    \end{bmatrix}
    \end{split}
\end{equation}
with
\begin{equation}
    \label{eq:D_G}
    ^t\mathbf{D}_j=
    \begin{bmatrix}
        \cos^2{^t\uptheta_j} & \cos{^t\uptheta_j}\sin{^t\uptheta_j} & -\cos^2{^t\uptheta_j} & -\cos{^t\uptheta_j}\sin{^t\uptheta_j}\\
         & \sin^2{^t\uptheta_j} & -\sin{^t\uptheta_j}\cos{^t\uptheta_j} & -\sin^2{^t\uptheta_j}\\
         & & \cos^2{^t\uptheta_j} & \sin{^t\uptheta_j}\cos{^t\uptheta_j}\\
        \mathrm{sym.} & & & \sin^2{^t\uptheta_j}
    \end{bmatrix},
    \qquad
    \mathbf{G}=
    \begin{bmatrix}
        1 & 0 & -1 & 0\\
        0 & 1 & 0 & -1\\
        -1 & 0 & 1 & 0\\
        0 & -1 & 0 & 1
    \end{bmatrix}.
\end{equation}
The angle $^t\uptheta_j$ describes the rotation of the element axis relative to its position in the undeformed state, measured in the local coordinate system. Here, $^0A_j$ is the cross-sectional area in the undeformed state, $^tS_{11,j}$ is the axial component of the second Piola--Kirchhoff stress tensor, and $C_{1111,j}$ is the axial component of the tangent elasticity tensor. Since $\mathbf{G}$ consists of positive and negative identity matrices, the following holds: $\mathbf{T}_j^\mathrm{T}\mathbf{G}\,\mathbf{T}_j=\mathbf{G}$. The scalar factor of the force vector is the axial force
\begin{equation}
    \label{eq:N_S}
    ^tN_j={^tS_{11,j}}\,{^0A_j}\,\frac{^tL_j}{^0L_j},
\end{equation}
which is referred to below as the prestressing force; tensile forces are counted as positive.
 
The stiffness matrix of the PE thus consists of the same two components as that of the CM in Eq.~\eqref{eq:K_CM}: a material stiffness matrix $^t\mathbf{K}_{\mathrm{m,PE},j}$ and an initial stress stiffness matrix $^t\mathbf{K}_{\upsigma\mathrm{,PE},j}$. However, since the axial force of a PE is generated by an actuator, the material stiffness does not result from a material law but rather from the characteristic curve of the actuator. Its slope—that is, the change in axial force with length—is referred to below as the actuator stiffness $^tk_j$. Using Eq.~\eqref{eq:N_S} and the Green--Lagrange strain $^tE_{11,j}=\left[({^tL_j})^2-({^0L_j})^2\right]/\left[2\,({^0L_j})^2\right]$, this requirement is given by
\begin{equation}
    \label{eq:dNdL}
    \frac{\mathrm{d}\,{^tN_j}}{\mathrm{d}\,{^tL_j}}
    =\frac{^0A_j}{^0L_j}\left({^tS_{11,j}}+C_{1111,j}\,\frac{({^tL_j})^2}{({^0L_j})^2}\right)
    \overset{!}{=}{^tk_j}.
\end{equation}
Solving Eq.~\eqref{eq:dNdL} for the prefactor of the material stiffness matrix and using Eq.~\eqref{eq:N_S} yields
\begin{equation}
    \label{eq:C_actuator}
    C_{1111,j}\,\frac{({^tL_j})^2}{({^0L_j})^3}\,{^0A_j}={^tk_j}-\frac{^tN_j}{^tL_j}.
\end{equation}
The quantity $C_{1111,j}$ is therefore not a material constant, but rather a tangent quantity derived from the actuator characteristic curve. Substituting Eq.~\eqref{eq:C_actuator} and $^0A_j\,{^tS_{11,j}}/ {^0L_j}={^tN_j}/{^tL_j}$ into Eq.~\eqref{eq:K_PE_Bathe} yields the stiffness matrix and the force vector of the PE, which are used in the following:
\begin{equation}
    \label{eq:K_PE}
    ^t\mathbf{K}_{\mathrm{PE},j}=\left({^tk_j}-\frac{^tN_j}{^tL_j}\right)\mathbf{T}_j^\mathrm{T}\,{^t\mathbf{D}_j}\,\mathbf{T}_j+\frac{^tN_j}{^tL_j}\,\mathbf{G},
    \qquad
    ^t\mathbf{f}_{\mathrm{PE},j}={^tN_j}\,\mathbf{T}_j^\mathrm{T}
    \begin{bmatrix}
        -\cos{^t\uptheta_j}\\ -\sin{^t\uptheta_j}\\ \cos{^t\uptheta_j}\\ \sin{^t\uptheta_j}
    \end{bmatrix}.
\end{equation}
 
The stiffness matrix in Eq.~\eqref{eq:K_PE} describes two effects. If the PE is rotated, the prestressing force continues to act along the element axis but changes its direction. In contrast, the PE counteracts a change in length with the actuator stiffness $^tk_j$. Two types of active PEs are considered:
\begin{itemize}
\item \textit{Actuators without intrinsic stiffness:} The actuator specifies the prestressing force and has no intrinsic stiffness even under deformation, i.e., $^tk_j=0$. This idealization corresponds to an actuator with ideal force control and serves to examine the effect of the prestressing force in isolation. The prestressing force may be a tensile or compressive force.
\item \textit{Idealized pneumatic muscles:} The prestressing force is generated by the internal pressure of a pneumatic artificial muscle. In addition to the effect of the prestressing force, the PE opposes a change in length with a stiffness of $^tk_j>0$, which results from the force--length characteristic curve of the muscle. Pneumatic muscles can only transmit tensile forces, so $^tN_j\geq0$ is required.
\end{itemize}
 
\paragraph{Idealized Pneumatic Muscle}
The pneumatic muscles are modeled as McKibben muscles, which consist of an elastic tube surrounded by a braided mesh shell. According to the idealized model of \cite{Chou1996}, the axial force of a muscle is
\begin{equation}
    \label{eq:PM_force}
    N=\frac{p_\mathrm{i}\left(3\,L^2-b_\mathrm{f}^2\right)}{4\uppi\,n_\mathrm{f}^2},
\end{equation}
where $L$ is the length, $p_\mathrm{i}$ is the internal pressure, $b_\mathrm{f}$ is the length of a thread, and $n_\mathrm{f}$ is the number of turns of a thread around the muscle axis. At constant pressure, the axial stiffness of the muscle is
\begin{equation}
    \label{eq:PM_stiffness_P}
    k=\frac{\partial N}{\partial L}=\frac{3\,p_\mathrm{i}\,L}{2\uppi\,n_\mathrm{f}^2}.
\end{equation}
For PE $j$, the thread length is determined from its initial length and the initial braid angle $\upvarphi_0$, which is the same for all PEs:
\begin{equation}
    \label{eq:PM_fiber}
    b_{\mathrm{f},j}=\frac{^0L_j}{\cos\upvarphi_0}.
\end{equation}
Eliminating the pressure using Eq.~\eqref{eq:PM_force} and equating the muscle force and length with the prestressing force and length of the PE $j$ yields the actuator stiffness at support point $t$:
\begin{equation}
    \label{eq:PM_stiffness}
    ^tk_j=\frac{6\,{^tN_j}~{^tL_j}}{3\,({^tL_j})^2-b_{\mathrm{f},j}^2}.
\end{equation}
The stiffness is thus determined entirely by the prestress, the current length, and the initial braid angle, and is substituted into Eq.~\eqref{eq:K_PE}.
 
Since this work is intended to demonstrate the feasibility of the approach, the idealized model specifically neglects the elasticity of the tube and the friction within the mesh, which in real muscles lead to a minimum pressure required for force development and to hysteresis \cite{Chou1996, Tondu2012}. In addition, the connectors are neglected, so that the length of the PE corresponds to the active length of the muscle.

\subsection{Prestressed Overall System}
\label{sec:prestressed_system}

The CM is discretized using $n_\mathrm{E}$ finite elements as described in Section~\ref{sec:compliant_structure}. The $n_\mathrm{C}$ PEs described in Section~\ref{sec:prestressing_elements} form a second mesh whose nodes are a subset of the corner nodes of the CM mesh. The stiffness matrices and internal force vectors of both meshes at support point $t$ are obtained by assembling Eqs.~\eqref{eq:K_CM} and \eqref{eq:f_CM}, and Eq.~\eqref{eq:K_PE}, respectively:
\begin{equation}
    \label{eq:K_CM_global}
    ^t\mathbf{K}_\mathrm{CM}=\sum_{e=1}^{n_\mathrm{E}}{^t\mathbf{K}_{\mathrm{CM},e}},
    \quad
    ^t\mathbf{f}_\mathrm{CM}=\sum_{e=1}^{n_\mathrm{E}}{^t\mathbf{f}_{\mathrm{CM},e}},
    \quad
    ^t\mathbf{K}_\mathrm{PE}=\sum_{j=1}^{n_\mathrm{C}}{^t\mathbf{K}_{\mathrm{PE},j}},
    \quad
    ^t\mathbf{f}_\mathrm{PE}=\sum_{j=1}^{n_\mathrm{C}}{^t\mathbf{f}_{\mathrm{PE},j}}.
\end{equation}
The element matrices and vectors are expanded to the dimension of the global quantities according to the mapping of their DoFs to the global DoFs \cite{Bathe2002}. Similarly, the global matrices $^t\mathbf{K}_{\mathrm{m,CM}}$ and $^t\mathbf{K}_{\upsigma,\mathrm{CM}}$ as well as the global change $^t\Delta\mathbf{K}_{\upsigma,\mathrm{CM}}$ of the initial stress stiffness matrix are obtained from Eqs.~\eqref{eq:K_CM}, \eqref{eq:Taylor_Ksigma}, and \eqref{eq:Ksigma_lin}.

The nodes of the PE mesh are selected in two steps. The mid-side nodes of the eight-node elements are not used as connection points for the PEs. To avoid very short PEs and an excessive number of candidates, the corner nodes are also thinned out: the nodes are processed sequentially, and any node whose distance to a previously retained node is less than $d_\mathrm{min}$ is discarded. All pairs of retained nodes whose distance is at least $l_\mathrm{min}$ form the $n_\mathrm{C}$ candidate PEs. For pneumatic muscles, candidates with ${^tL_j}\leq b_{\mathrm{f},j}/\sqrt{3}$ at any support point are additionally removed, since a muscle can no longer generate a tensile force there and Eq.~\eqref{eq:PM_stiffness} becomes singular.

In the state $^t\mathbf{u}$ of the natural kinematics, the unprestressed CM is held in place by the external nodal forces $^t\mathbf{r}_\mathrm{CM}={^t\mathbf{f}_\mathrm{CM}}$. The prestress is intended to change the primary stiffness along the natural kinematics to ${^t\uprho}\,{^t\uplambda_{\mathrm{CM},1}}$, where the stiffness ratio $^t\uprho$ is prescribed by the designer. A lower stiffness means that a smaller external load suffices to deform the CM into the same state; the difference is provided by the PEs, which act along the motion. As for a spring, whose force is the integral of its stiffness over the deflection, the required load follows from integrating the stiffness along the natural kinematics. With $q$ as the arc length of the displacement vector along the natural kinematics, the prestressed CM is therefore held in $^t\mathbf{u}$ by the reduced load ${^t\upkappa}\,{^t\mathbf{r}_\mathrm{CM}}$ with the load factor
\begin{equation}
    \label{eq:load_factor}
    ^t\upkappa=\frac{\int_0^{^tq}\uprho\,\uplambda_{\mathrm{CM},1}\,\mathrm{d}q}{\int_0^{^tq}\uplambda_{\mathrm{CM},1}\,\mathrm{d}q}.
\end{equation}
Whereas $^t\uprho$ prescribes the slope of the force--displacement relation at the support point, $^t\upkappa$ describes the resulting ratio of the forces; for a constant stiffness ratio, both coincide. The integrals are evaluated numerically over the increments of the natural kinematics.

The tangent stiffness matrix of the prestressed CM with a linearized prestress effect at support point $t$ is then given by
\begin{equation}
    \label{eq:K_total}
    ^t\mathbf{K}={^t\mathbf{K}_{\mathrm{CM}}}+{^t\Delta\mathbf{K}_{\upsigma,\mathrm{CM}}}\!\left({^t\Delta\mathbf{u}}\right)+{^t\mathbf{K}_\mathrm{PE}},
\end{equation}
where $^t\Delta\mathbf{u}$ is the change in deformation of the CM caused by the reduction of the external load and by the prestressing forces. According to Eq.~\eqref{eq:K_PE}, $^t\mathbf{K}_\mathrm{PE}$ is linear in the prestressing forces for both actuators without intrinsic stiffness and idealized pneumatic muscles, while ${^t\Delta\mathbf{K}_{\upsigma,\mathrm{CM}}}$ is linear in $^t\Delta\mathbf{u}$ according to Eq.~\eqref{eq:Ksigma_lin}.

To relate $^t\Delta\mathbf{u}$ to the prestressing forces, each candidate PE is considered individually. Isolating PE $j$, its forces ${}^t\mathbf{f}_{\mathrm{PE},j}$ act on the compliant structure with opposite sign at its two attachment nodes. These forces depend only on the prestressing force and the current geometry of the PE. They cause a change in deformation $^t\Delta\mathbf{u}_j$ of the entire CM. If this change is small, it can be approximated by a single linear calculation step using the stiffness matrix of the unprestressed structure instead of an iterative solution \cite{Przemieniecki1968}:
\begin{equation}
    \label{eq:Delta_u}
    ^t\Delta\mathbf{u}_j=-{^t\mathbf{K}_\mathrm{CM}^{-1}}\,{^t\mathbf{f}_{\mathrm{PE},j}},
\end{equation}
where $^t\mathbf{f}_{\mathrm{PE},j}$ is extended to the global DoFs as in Eq.~\eqref{eq:K_CM_global}, and only the support conditions of the CM are taken into account. Correspondingly, the reduction of the external load to ${^t\upkappa}\,{^t\mathbf{r}_\mathrm{CM}}$ changes the deformation by
\begin{equation}
    \label{eq:Delta_u_r}
    ^t\Delta\mathbf{u}_\mathrm{r}=-\left(1-{^t\upkappa}\right){^t\mathbf{K}_\mathrm{CM}^{-1}}\,{^t\mathbf{r}_\mathrm{CM}}.
\end{equation}

Since $^t\mathbf{f}_{\mathrm{PE},j}$ is linear in $^tN_j$ according to Eq.~\eqref{eq:K_PE}, this also holds for $^t\Delta\mathbf{u}_j$ according to Eq.~\eqref{eq:Delta_u}, and thus for the change $^t\Delta\mathbf{K}_{\upsigma,\mathrm{CM},j}={^t\Delta\mathbf{K}_{\upsigma,\mathrm{CM}}}({^t\Delta\mathbf{u}_j})$. Using $^t\Delta\mathbf{u}={^t\Delta\mathbf{u}_\mathrm{r}}+\sum_j{^t\Delta\mathbf{u}_j}$, the contributions can be superimposed, and Eq.~\eqref{eq:K_total} yields
\begin{equation}
    \label{eq:K_lin}
    ^t\mathbf{K}={^t\mathbf{K}_\mathrm{CM}}+{^t\Delta\mathbf{K}_{\upsigma,\mathrm{CM}}}\!\left({^t\Delta\mathbf{u}_\mathrm{r}}\right)+\sum_{j=1}^{n_\mathrm{C}}\left({^t\Delta\mathbf{K}_{\upsigma,\mathrm{CM},j}}+{^t\mathbf{K}_{\mathrm{PE},j}}\right).
\end{equation}
The second term is independent of the prestressing forces. Higher-order terms in $^t\Delta\mathbf{u}$, the change in $^t\mathbf{K}_{\mathrm{m,CM}}$ and in the geometry of the PEs due to $^t\Delta\mathbf{u}$, and the change in stiffness due to the prestress when calculating $^t\Delta\mathbf{u}$ are neglected, since Eqs.~\eqref{eq:Delta_u} and \eqref{eq:Delta_u_r} are solved using $^t\mathbf{K}_\mathrm{CM}$ instead of $^t\mathbf{K}$. Equation~\eqref{eq:load_factor} assumes that the prestressed CM follows its natural kinematics, so that the integral of the primary stiffness along $q$ corresponds to the force along the motion.
\section{Optimization Problem}
\label{sec:optimization_problem}
 
The optimization problem builds on the formulations presented in \cite{Mauser2020, Mauser2022} for optimizing prestress under small deformations and strains. The formulation from \cite{Mauser2022} was extended to large deformations and strains in \cite{Seltmann2025a}. In the cited works, the positions of the PEs are optimized by selecting them from a set of candidate PEs. This approach is adopted here. The influence of the prestress is evaluated based on Eq.~\eqref{eq:K_lin} derived in Section~\ref{sec:prestressed_system}. Unlike in \cite{Seltmann2025a}, where the prestressing forces at each support point are determined independently of one another, here they are linked via a coupling function.
 
The prestressing force of each candidate is decomposed into a tensile and a compressive component at each support point,
\begin{equation}
    \label{eq:N_split}
    ^tN_j={^tx_j^+}-{^tx_j^-},\qquad {^tx_j^+},{^tx_j^-}\in\mathbb{R}_{\geq0}.
\end{equation}
Since $^t\mathbf{f}_{\mathrm{PE},j}$, $^t\Delta\mathbf{K}_{\upsigma,\mathrm{CM},j}$, and $^t\mathbf{K}_{\mathrm{PE},j}$ are linear in $^tN_j$, all contributions are calculated once for $^tN_j=1$ and scaled by $^tx_j^+-{^tx_j^-}$. With the stiffness contribution $^t\mathbf{K}_j={^t\Delta\mathbf{K}_{\upsigma,\mathrm{CM},j}}+{^t\mathbf{K}_{\mathrm{PE},j}}$ of candidate $j$ for $^tN_j=1$, Eq.~\eqref{eq:K_lin} becomes
\begin{equation}
    \label{eq:K_x}
    ^t\mathbf{K}(\mathbf{x})={^t\mathbf{K}_\mathrm{CM}}+{^t\Delta\mathbf{K}_{\upsigma,\mathrm{CM}}}\!\left({^t\Delta\mathbf{u}_\mathrm{r}}\right)+\sum_{j=1}^{n_\mathrm{C}}\left({^tx_j^+}-{^tx_j^-}\right){^t\mathbf{K}_j}.
\end{equation}
 
The eigenmodes $^t\bm{\upchi}_i$ are obtained from the eigenvalue problem~\eqref{eq:Eigenproblem} of the unprestressed CM and are assumed to remain approximately unchanged by the prestress. Substituting Eq.~\eqref{eq:K_x} into the Rayleigh quotient with the normalization~\eqref{eq:normalization} yields
\begin{equation}
    \label{eq:modal_stiffness}
    {^t\tilde{\uplambda}_i(\mathbf{x})}={^t\bm{\upchi}_i^\mathrm{T}}\,{^t\mathbf{K}(\mathbf{x})}\,{^t\bm{\upchi}_i}
    ={^t\uplambda_{\mathrm{CM},i}}+{^t\tilde{\uplambda}_{\mathrm{r},i}}+\sum_{j=1}^{n_\mathrm{C}}\left({^tx_j^+}-{^tx_j^-}\right){^t\tilde{\uplambda}_{i,j}},
\end{equation}
with
\begin{equation}
    \label{eq:modal_contributions}
    {^t\tilde{\uplambda}_{\mathrm{r},i}}={^t\bm{\upchi}_i^\mathrm{T}}\,{^t\Delta\mathbf{K}_{\upsigma,\mathrm{CM}}}\!\left({^t\Delta\mathbf{u}_\mathrm{r}}\right){^t\bm{\upchi}_i},
    \qquad
    {^t\tilde{\uplambda}_{i,j}}={^t\bm{\upchi}_i^\mathrm{T}}\,{^t\mathbf{K}_j}\,{^t\bm{\upchi}_i},
\end{equation}
where the index $i=1\ldots1+\upeta$ covers the kinematic eigenmode and the $\upeta$ parasitic eigenmodes considered, $^t\uplambda_{\mathrm{CM},i}$ are the eigenvalues of the unprestressed CM and ${^t\tilde{\uplambda}_i}$ approximate the eigenvalues of the prestressed CM. The term ${^t\tilde{\uplambda}_{\mathrm{r},i}}$ results from the reduction of the external load and ${^t\tilde{\uplambda}_{i,j}}$ from candidate $j$. Analogously, the forces of the PEs acting on the CM are projected onto the eigenmodes. With the modal force ${^tR_{i,j}}=-{^t\bm{\upchi}_i^\mathrm{T}}\,{^t\mathbf{f}_{\mathrm{PE},j}}$ of candidate $j$ for $^tN_j=1$, the modal forces of all PEs are
\begin{equation}
    \label{eq:modal_forces}
    {^tR_i}(\mathbf{x})=\sum_{j=1}^{n_\mathrm{C}}\left({^tx_j^+}-{^tx_j^-}\right){^tR_{i,j}}.
\end{equation}
With the exception of the design variables, all terms in Eqs.~\eqref{eq:modal_stiffness} and \eqref{eq:modal_forces} are constant.
 
The prestressing force of a PE is adjusted by the actuator along the natural kinematics; in the case of a pneumatic muscle, for example, by changing the internal pressure. Since this adjustment results from the actuator control and not from its force--length characteristic, it is not included in the actuator stiffness $^tk_j$. It is described by a third-degree polynomial in the change in length,
\begin{equation}
    \label{eq:coupling_function}
    ^tN_j=a_j\,({^t\Delta L_j})^3+b_j\,({^t\Delta L_j})^2+c_j\,{^t\Delta L_j}+{^0N_j},
\end{equation}
where $^0N_j={^0x_j^+}-{^0x_j^-}$ is the prestressing force in the undeformed state $t=0$. The quadratic and cubic terms allow progressive and degressive behavior to be represented independently for elongation and shortening of the PE. Since $^t\Delta L_j$ is determined by the natural kinematics and the change in length of the PE due to the prestress is negligible, Eq.~\eqref{eq:coupling_function} is linear in the coefficients $a_j$, $b_j$, and $c_j$, which are introduced as additional design variables. In principle, any function of the change in length that is linear in its coefficients can be used, so that the optimization problem remains linear.
 
With these quantities, the optimization problem reads
\begin{align}
\label{eq:optimization}
\min_{\mathbf{x},\mathbf{z}} \quad & f(\mathbf{x}) = \sum_{t=0}^{n_\mathrm{t}-1}\sum_{j=1}^{n_\mathrm{C}} \left( {^tx_j^+} + {^tx_j^-} \right) + w_r\sum_{j=1}^{n_\mathrm{C}}r_j \\
\text{s.t.} \quad
& \left({^t\uprho}-\upepsilon_\uprho\right){^t\uplambda_{\mathrm{CM},1}} \leq {^t\tilde{\uplambda}_1}(\mathbf{x}) \leq \left({^t\uprho}+\upepsilon_\uprho\right){^t\uplambda_{\mathrm{CM},1}}, \nonumber\\
& \left|{^tR_1}(\mathbf{x})-\left(1-{^t\upkappa}\right){^t\bm{\upchi}_1^\mathrm{T}}\,{^t\mathbf{r}_\mathrm{CM}}\right| \leq {^tR_\mathrm{tol}}, \nonumber\\
& \left|{^tR_i}(\mathbf{x})\right| \leq R_\mathrm{max},\quad i=2\ldots 1+\upeta, \nonumber\\
& \upbeta~{^t\tilde{\uplambda}_1}(\mathbf{x})~{^t\uplambda_{\mathrm{CM},i}} - {^t\tilde{\uplambda}_i}(\mathbf{x})~{^t\uplambda_{\mathrm{CM},1}} \leq 0,\quad i=2\ldots 1+\upeta, \nonumber\\
& \left|{^tx_j^+}-{^tx_j^-}-\left(a_j\,({^t\Delta L_j})^3+b_j\,({^t\Delta L_j})^2+c_j\,{^t\Delta L_j}+{^0N_j}\right)\right|\leq r_j, \nonumber\\
& {^tx_j^+}+{^tx_j^-} \leq N_\mathrm{max}~z_j, \nonumber\\
& \sum_{j=1}^{n_\mathrm{C}} z_j \leq z_\mathrm{max}, \nonumber\\
& {^tx_j^+}, {^tx_j^-}, r_j \geq 0,\quad z_j\in\{0,1\}, \nonumber\\
& t=0\ldots n_\mathrm{t}-1,\quad j=1\ldots n_\mathrm{C}. \nonumber
\end{align}
 
The objective function minimizes the sum of the tensile and compressive prestressing forces across all candidates and support points, and thus the total applied prestress. Decomposing the prestressing forces into separate nonnegative tensile and compressive components allows for linear terms in the objective function, thereby avoiding the minimization of absolute values. The second term penalizes deviations from the coupling function with the weight $w_r$.
 
The first constraint ensures that the primary stiffness of the prestressed CM at each support point lies within a tolerance band around the target value ${^t\uprho}\,{^t\uplambda_{\mathrm{CM},1}}$ defined in Section~\ref{sec:prestressed_system}; via ${^t\tilde{\uplambda}_{\mathrm{r},1}}$, it accounts for the change in stiffness caused by the reduction of the external load. The tolerance $\upepsilon_\uprho$ describes the permissible deviation. Compressive forces and, more generally, prestressing forces that reduce the primary stiffness can lead to an indefinite stiffness matrix and thus to an unstable CM. Positive values $^t\uprho-\upepsilon_\uprho>0$ prevent this along the kinematic eigenmode and, together with the fourth constraint, also along the $\upeta$ parasitic eigenmodes under consideration.
 
The second and third constraints ensure that the prestressed CM remains in the state $^t\mathbf{u}$ of the natural kinematics under the reduced external load ${^t\upkappa}\,{^t\mathbf{r}_\mathrm{CM}}$. Along the kinematic eigenmode, the forces of the PEs have to provide the share $(1-{^t\upkappa})$ of the external load that is no longer applied; the tolerance $^tR_\mathrm{tol}=\max\left(\upepsilon_\uprho\left|\left(1-{^t\upkappa}\right){^t\bm{\upchi}_1^\mathrm{T}}\,{^t\mathbf{r}_\mathrm{CM}}\right|,\,R_\mathrm{max}\right)$ permits small deviations. Along the $\upeta$ parasitic eigenmodes with the smallest eigenvalues, the forces of the PEs are limited to $R_\mathrm{max}$, so that they do not cause undesired deformations. Together, both constraints support the assumption of small changes in deformation from Section~\ref{sec:prestressed_system}; deformation components along the remaining eigenmodes are limited by their larger eigenvalues.
 
The precision of the CM, measured by its selectivity, is to be maintained or improved at every support point under prestress. To this end, the fourth constraint requires ${^t\tilde{\uplambda}_i}/{^t\tilde{\uplambda}_1}\geq\upbeta~{^t\uplambda_{\mathrm{CM},i}}/ {^t\uplambda_{\mathrm{CM},1}}$ for the first $\upeta$ parasitic eigenmodes in a form that is linear in the design variables, which is valid since ${^t\tilde{\uplambda}_1}>0$ by the first constraint. For $\upbeta=1$, the selectivity of the unprestressed state is preserved; for $\upbeta>1$, it is increased.
 
The fifth constraint couples the prestressing forces of a candidate at all support points via the coupling function~\eqref{eq:coupling_function}. Since the error variable $r_j$ appears in all coupling constraints of candidate $j$ and is minimized in the objective function, it takes on the largest deviation of the prestressing force from the coupling function across all support points at the optimum. The coupling is therefore not strictly enforced but balanced against the other requirements via the weight $w_r$.
 
The selection of the PEs is controlled by a binary variable $z_j\in\{0,1\}$ for each candidate, which indicates whether candidate $j$ is selected ($z_j=1$) or not ($z_j=0$). The constraint ${^tx_j^+}+{^tx_j^-}\leq N_\mathrm{max}\,z_j$ links the prestressing forces to the binary variables. For $z_j=0$, it enforces $^tx_j^+={^tx_j^-}=0$ at all support points, and candidate $j$ carries no prestress. For $z_j=1$, it limits the magnitude of the prestressing force to $N_\mathrm{max}$; if no actuator limit is specified, $N_\mathrm{max}$ is chosen as small as possible without restricting the solution. The number of selected PEs is directly limited by the constraint $\sum_j z_j\leq z_\mathrm{max}$. In contrast to \cite{Mauser2020,Mauser2022,Seltmann2025a}, in which the number of PEs is not limited, this ensures for the first time that the required stiffness is achieved with a small number of PEs. Alternatively, the number of PEs could be minimized by adding a weighted sum of the binary variables to the objective function. The direct constraint is preferred here because it avoids an additional weighting factor and allows the number of actuators to be specified as a design requirement.
 
For pneumatic muscles, which can transmit only tensile forces, the optimization problem~\eqref{eq:optimization} is supplemented by the constraint $^tx_j^-=0$. For actuators without intrinsic stiffness, which can transmit both tensile and compressive forces, this constraint does not apply.
 
The continuous design variables $^tx_j^\pm$, $a_j$, $b_j$, $c_j$, and $r_j$ are grouped into the vector $\mathbf{x}$, and the binary variables into the vector $\mathbf{z}$. The objective function and all constraints in Eq.~\eqref{eq:optimization} are linear, and the design variables are partly continuous and partly binary. The optimization problem is therefore a mixed-integer linear program (MILP). Mixed-integer problems are generally more computationally intensive than purely linear ones.
\section{Implementation}
\label{sec:implementation}

\begin{figure}[htbp]
  \centering
  \includegraphics[width=1.0\textwidth]{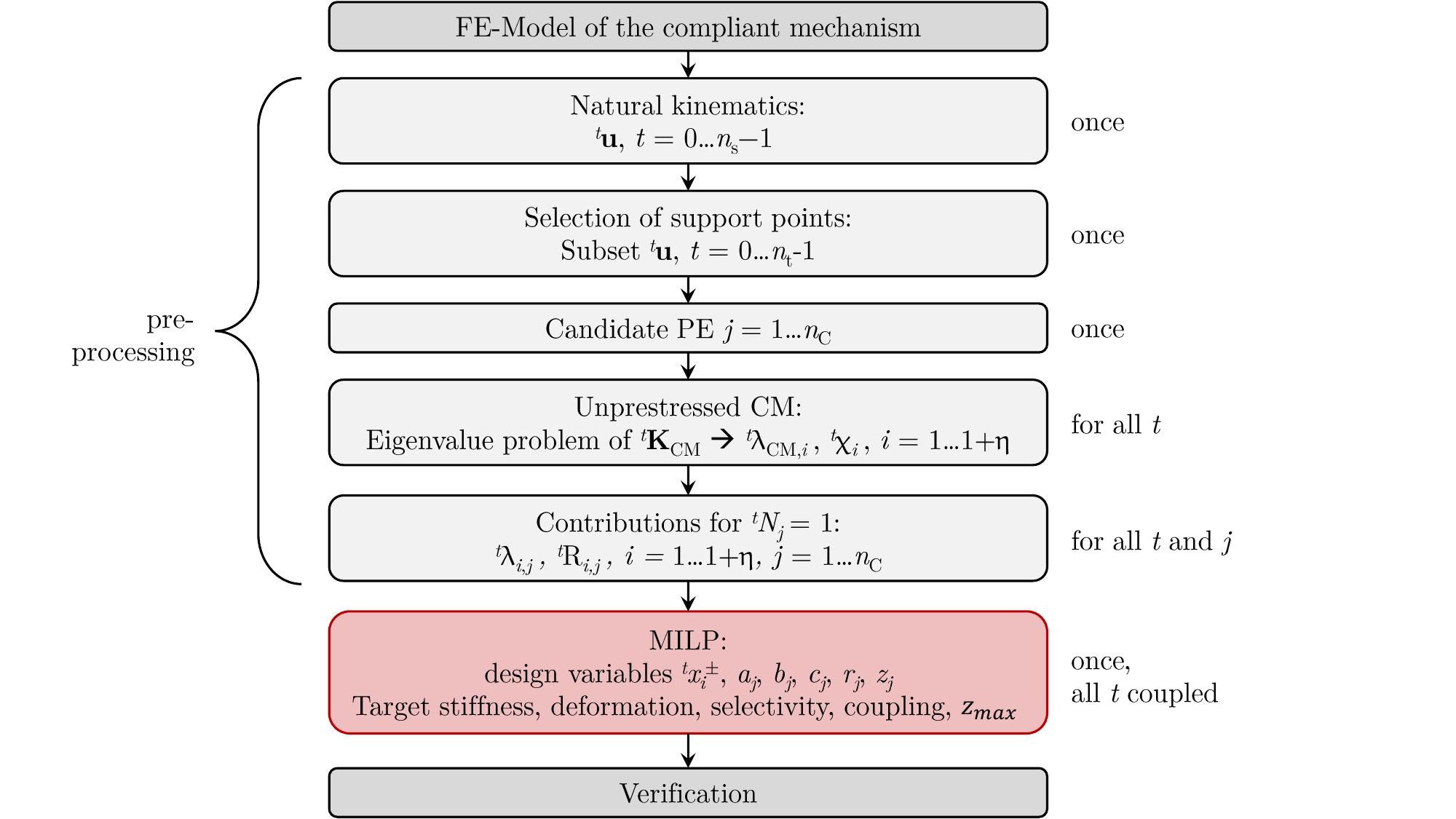}
  \caption{Optimization Process}
  \label{fig:flowchart}
\end{figure}

Figure~\ref{fig:flowchart} shows the optimization process. The CM is built and meshed as an FE model in Abaqus. The node coordinates and the assignment of nodes to elements are exported and serve as input data for the implementation in MATLAB, which encompasses all subsequent steps.

First, the natural kinematics are calculated according to Section~\ref{sec:natural_kinematics} in small increments across the entire deformation range. Each $n_\mathrm{inc}$-th increment is used as a support point $t=0\ldots n_\mathrm{t}-1$ for the optimization. Subsequently, the candidate PEs are determined according to Section~\ref{sec:prestressed_system}. For practical implementation, $l_\mathrm{min}$ would need to be adjusted to the dimensions of available actuators, including their connectors. Since the aim here is to demonstrate the feasibility of the approach, this step is omitted, and $l_\mathrm{min}$ is chosen as a model parameter. For the initial braid angle of the muscles, $\upvarphi_0=25^\circ$ is chosen, which lies within the typical range of $20^\circ$ to $30^\circ$ for McKibben muscles \cite{Tondu2012}. The muscle candidates excluded according to Section~\ref{sec:prestressed_system} are removed from the optimization by setting $z_j=0$.

At each support point, the first $1+\upeta$ eigenvalues and eigenmodes of the unprestressed CM are calculated, since only these are included in the optimization. The load factor $^t\upkappa$ is obtained from Eq.~\eqref{eq:load_factor} by numerical integration over the increments of the natural kinematics, and the contributions $^t\tilde{\uplambda}_{\mathrm{r},i}$ of the load reduction follow from Eqs.~\eqref{eq:Delta_u_r} and \eqref{eq:modal_contributions}. Next, for all candidates and support points, $^t\Delta\mathbf{u}_j$, $^t\Delta\mathbf{K}_{\upsigma,\mathrm{CM},j}$ and $^t\mathbf{K}_{\mathrm{PE},j}$ are calculated for $^tN_j=1$, and the modal contributions $^t\tilde{\uplambda}_{i,j}$ and modal forces $^tR_{i,j}$ are derived from these according to Eqs.~\eqref{eq:modal_contributions} and \eqref{eq:modal_forces}. Since the number of calculations grows with $n_\mathrm{C}\cdot n_\mathrm{t}$, this is the most computationally intensive step. Owing to the linearization, the candidates are independent of one another, so the calculations are parallelized over the candidates. The optimization problem~\eqref{eq:optimization} is solved using MATLAB's branch-and-bound-based solver \texttt{intlinprog} \cite{MATLAB_intlinprog}, which, provided the problem is solvable and bounded, finds the global optimum within the specified tolerances.

None of the steps performed so far requires the equilibrium iteration typically used in nonlinear FE calculations: For the natural kinematics, the displacements in all DoFs are specified, and the effect of the prestress is approximated by a single linear calculation step, as described in Section~\ref{sec:prestressed_system}. To verify this linearization, the CM with optimized prestress is analyzed at each support point using the complete nonlinear model. To do this, the displacement boundary conditions of the natural kinematics are replaced by the reduced load ${^t\upkappa}\,{^t\mathbf{r}_\mathrm{CM}}$, the PEs are applied with the optimized prestressing forces $^tN_j$, and the static equilibrium
\begin{equation}
    \label{eq:residual}
    {^t\upkappa}\,{^t\mathbf{r}_\mathrm{CM}} - {^t\mathbf{f}_\mathrm{CM}} - {^t\mathbf{f}_\mathrm{PE}} =\mathbf{0}
\end{equation}
is solved using the Newton--Raphson method, with only the boundary conditions of the CM specified. In each iteration $s_\mathrm{N}$,
\begin{equation}
    \label{eq:newton_raphson}
    \left({^t\mathbf{K}_\mathrm{CM}}+{^t\mathbf{K}_\mathrm{PE}}\right)^{(s_\mathrm{N}-1)}\,\Delta\mathbf{u}^{(s_\mathrm{N})} ={^t\upkappa}\,{^t\mathbf{r}_\mathrm{CM}} - {^t\mathbf{f}_\mathrm{CM}}^{(s_\mathrm{N}-1)} - {^t\mathbf{f}_\mathrm{PE}}^{(s_\mathrm{N}-1)}
\end{equation}
is solved, and $\mathbf{u}^{(s_\mathrm{N})}=\mathbf{u}^{(s_\mathrm{N}-1)}+\Delta\mathbf{u}^{(s_\mathrm{N})}$ is set until the residual force falls below the tolerance $\upepsilon_\mathrm{N}$. The magnitudes of the prestressing forces remain unchanged; only their direction follows the deformation. The difference between the resulting equilibrium state and $^t\mathbf{u}$ indicates the undesired deformation caused by the prestress. The first two eigenvalues of the tangent stiffness matrix in this state yield the primary stiffness, which is compared with the target value ${^t\uprho}\,{^t\uplambda_{\mathrm{CM},1}}$, and the selectivity.

The parameters that are selected identically for all examples are summarized in Table~\ref{tab:parameters}.

\begin{table}[htbp]
\centering
\caption{Parameters for Modeling, Optimization, and Verification}
\label{tab:parameters}
\begin{tabular}{@{}llll@{}}
\toprule
Parameter & Symbol & Value & Unit\\
\midrule
\multicolumn{4}{@{}l}{\textit{Compliant mechanism}}\\
Element thickness & $s_\mathrm{E}$ & 20 & mm \\
First Lamé constant & $\uplambda_\mathrm{M}$ & 121.15 & GPa \\
Second Lamé constant & $\upmu_\mathrm{M}$ & 80.77 & GPa \\
\addlinespace
\multicolumn{4}{@{}l}{\textit{Natural kinematics}}\\
Increment parameter & $\upalpha_\mathrm{i}$ & 0.01 & mm \\
Number of points on the natural kinematics & $n_\mathrm{s}$ & 55\,000 & -- \\
Increments between support points & $n_\mathrm{inc}$ & 5\,000 & -- \\
Number of support points & $n_\mathrm{t}$ & 12 & -- \\
\addlinespace
\multicolumn{4}{@{}l}{\textit{Prestressing elements}}\\
Minimum distance between nodes & $d_\mathrm{min}$ & 4 & mm \\
Minimum length of the candidate PEs & $l_\mathrm{min}$ & 20 & mm \\
Initial braid angle (pneumatic muscle) & $\upvarphi_0$ & 25 & $^\circ$ \\
\addlinespace
\multicolumn{4}{@{}l}{\textit{Optimization}}\\
Target stiffness ratio & $^t\uprho$ & 0.5 & -- \\
Tolerance of the stiffness ratio & $\upepsilon_\uprho$ & 0.01 & -- \\
Number of parasitic eigenmodes considered & $\upeta$ & 3 & -- \\
Maximum modal force & $R_\mathrm{max}$ & 1 & N \\
Minimum selectivity ratio & $\upbeta$ & 1 & -- \\
Weighting of the deviation from the coupling function & $w_r$ & 1\,000 & -- \\
Maximum prestressing force & $N_\mathrm{max}$ & 5000 & N \\
\addlinespace
\multicolumn{4}{@{}l}{\textit{Verification}}\\
Tolerance of the Newton--Raphson method & $\upepsilon_\mathrm{N}$ & $10^{-5}$ & N \\
\bottomrule
\end{tabular}
\end{table}
\section{Application Examples}
\label{sec:examples}

In the following, the method is applied to a cartwheel hinge and a compliant translational joint, which are chosen following \cite{Mauser2020,Mauser2022}. For both CMs, optimizations are carried out with actuators without intrinsic stiffness as well as with idealized pneumatic muscles. In principle, the method is applicable to arbitrary CMs; the assumptions of the linearization are best satisfied for CMs with high selectivity.

\subsection{Cartwheel Hinge}
\label{sec:cartwheel}

\begin{figure}[htbp]
  \centering
  \includegraphics[width=0.7\textwidth]{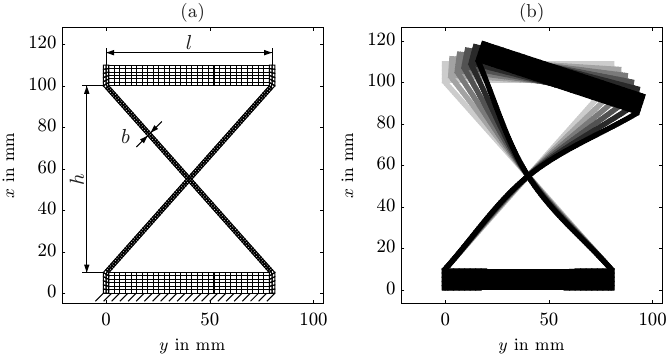}
  \caption{Cartwheel hinge: (a)~geometry and FE mesh with the dimensions $b$, $h$, and $l$; (b)~natural kinematics, shown for every $11\,000$th increment from light (undeformed) to dark.}
  \label{fig:cartwheel}
\end{figure}

The cartwheel hinge consists of two leaf springs of width $b=2$~mm, which are connected at their centers and link two rigid blocks at a distance of $h=90$~mm in an X shape; the blocks have the length $l=80$~mm, see Fig.~\ref{fig:cartwheel}(a). The lower block is clamped. The structure is meshed with $n_\mathrm{E}=800$ elements according to Section~\ref{sec:compliant_structure}; material parameters and thickness are listed in Table~\ref{tab:parameters}.

Figure~\ref{fig:cartwheel}(b) shows the natural kinematics of the hinge. The upper block rotates about the connection point of the leaf springs, which remains almost stationary, while the leaf springs deform increasingly in an S shape. The natural kinematics are calculated in $n_\mathrm{s}=55\,000$ increments up to a rotation angle of approximately $18^\circ$. Every $5\,000$th increment is used as a support point for the optimization, which results in $n_\mathrm{t}=12$ support points. The optimization considers $n_\mathrm{C}=11\,561$ candidate PEs.

\begin{figure}[htbp]
    \centering
    \includegraphics[width=1.0\textwidth]{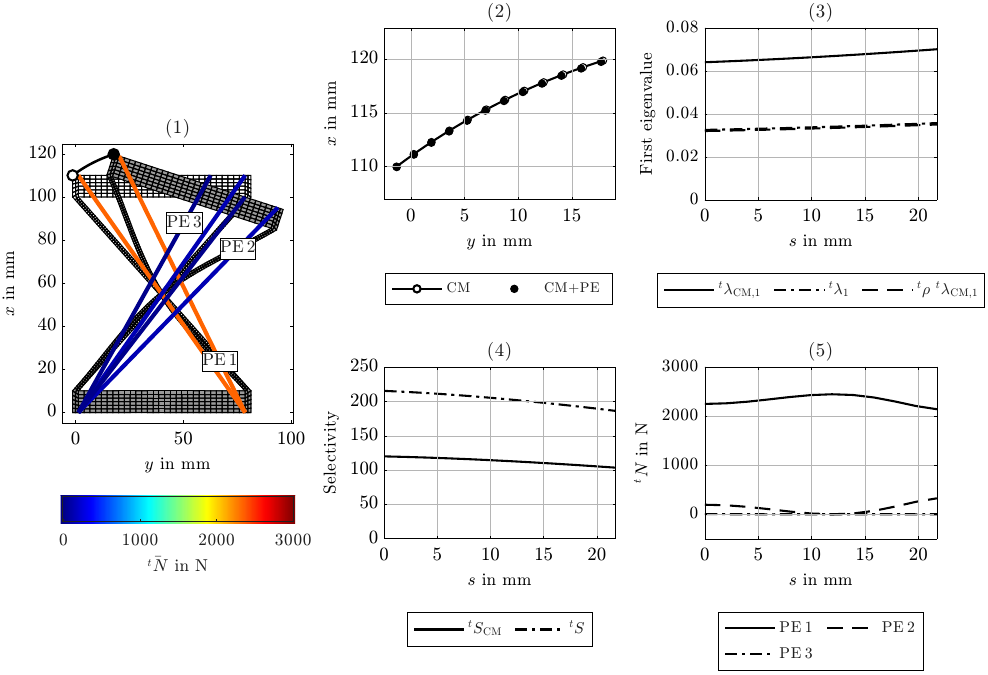}
    \caption{Optimization result of the cartwheel hinge with actuators without intrinsic stiffness: (1)~optimized PEs, colored according to their mean prestressing force $\bar{N}_j$; (2)~path of a node on the upper block without (CM) and with PEs (CM+PE); (3)~primary stiffness of the unprestressed hinge $^t\uplambda_{\mathrm{CM},1}$ and of the prestressed hinge $^t\uplambda_{1}$ as well as target value ${^t\uprho}\,{^t\uplambda_{\mathrm{CM},1}}$; (4)~selectivity of the unprestressed hinge $^tS_\mathrm{CM}$ and of the prestressed hinge $^tS$; (5)~prestressing forces of the PEs.}
    \label{fig:cartwheel_result}
\end{figure}

For the optimization with actuators without intrinsic stiffness, the parameters are chosen according to Table~\ref{tab:parameters}, and the number of PEs is limited to $z_\mathrm{max}=3$. Figure~\ref{fig:cartwheel_result} summarizes the result.

The optimization result comprises three PEs, see Fig.~\ref{fig:cartwheel_result}(1). PE\,1 runs diagonally from the upper left corner of the upper block to the lower right corner of the lower block. PE\,2 and PE\,3 both run from the lower left corner of the lower block to the upper block, PE\,2 to its upper right corner and PE\,3 to its upper side slightly further to the left.

Figure~\ref{fig:cartwheel_result}(2) shows the path of the node marked in Fig.~\ref{fig:cartwheel_result}(1) with and without PEs; its arc length $s$ serves as the abscissa in Fig.~\ref{fig:cartwheel_result}(3) to (5). The prestressed CM remains close to its natural kinematics, with only small deviations. The heuristically chosen bound $R_\mathrm{max}>0$ for the modal forces is necessary for this: for $R_\mathrm{max}=0$, the forces of all PEs would have to cancel each other exactly along the parasitic eigenmodes considered, for which, in general, no solution exists with few PEs.

Figure~\ref{fig:cartwheel_result}(3) compares the primary stiffness of the prestressed hinge, calculated with the Newton--Raphson method according to Section~\ref{sec:implementation}, with the target value. The primary stiffness of the unprestressed hinge increases slightly with increasing deformation; that of the prestressed hinge follows the target curve almost exactly over the entire deformation range. Since the prestress mainly reduces the primary stiffness, while the stiffness of the parasitic eigenmodes hardly changes, the selectivity increases considerably compared with the unprestressed hinge over the entire deformation range, see Fig.~\ref{fig:cartwheel_result}(4). The selectivity constraint is therefore not active in this example.

The prestressing forces in Fig.~\ref{fig:cartwheel_result}(5) show that PE\,1 carries the major part of the prestress, with a tensile force between approximately 2200~N and 2500~N. The force in PE\,2 decreases from approximately 200~N to almost zero in the middle of the deformation range and increases again to approximately 300~N towards its end. PE\,3 is practically unloaded over the entire deformation range and only serves to fine-tune the solution. The optimized coefficients of the coupling functions and the error variables are listed in Table~\ref{tab:cartwheel_coefficients}. For all three PEs, $r_j=0$ holds, i.e., the prestressing forces follow the coupling functions exactly at all support points.

\begin{table}[htbp]
\centering
\caption{Coefficients of the coupling functions and error variables of the optimized PEs of the cartwheel hinge.}
\label{tab:cartwheel_coefficients}
\begin{tabular}{@{}lrrrrr@{}}
\toprule
PE & $a_j$ in N/mm$^3$ & $b_j$ in N/mm$^2$ & $c_j$ in N/mm & $^0N_j$ in N & $r_j$ in N \\
\midrule
\multicolumn{6}{@{}l}{\textit{Actuators without intrinsic stiffness} ($z_\mathrm{max}=3$)}\\
PE\,1 & 2\,247.51 & -197.44 & -787.98 & -730.07 & 0 \\
PE\,2 & 194.70 & 213.25 & 835.24 & 748.40 & 0 \\
PE\,3 & 4.63 & 14.47 & 7.13 & -16.40 & 0 \\
\addlinespace
\multicolumn{6}{@{}l}{\textit{Idealized pneumatic muscles} ($z_\mathrm{max}=3$)}\\
PE\,1 & 0.50 & -109.48 & -383.64 & 2\,275.86 & 0 \\
PE\,2 & -5\,391.86 & 2\,164.61 & -270.60 & 323.00 & 0 \\
PE\,3 & 39\,561.27 & -1\,948.85 & 1\,312.25 & 170.42 & 0 \\
\bottomrule
\end{tabular}
\end{table}

\begin{figure}[htbp]
    \centering
    \includegraphics[width=1.0\textwidth]{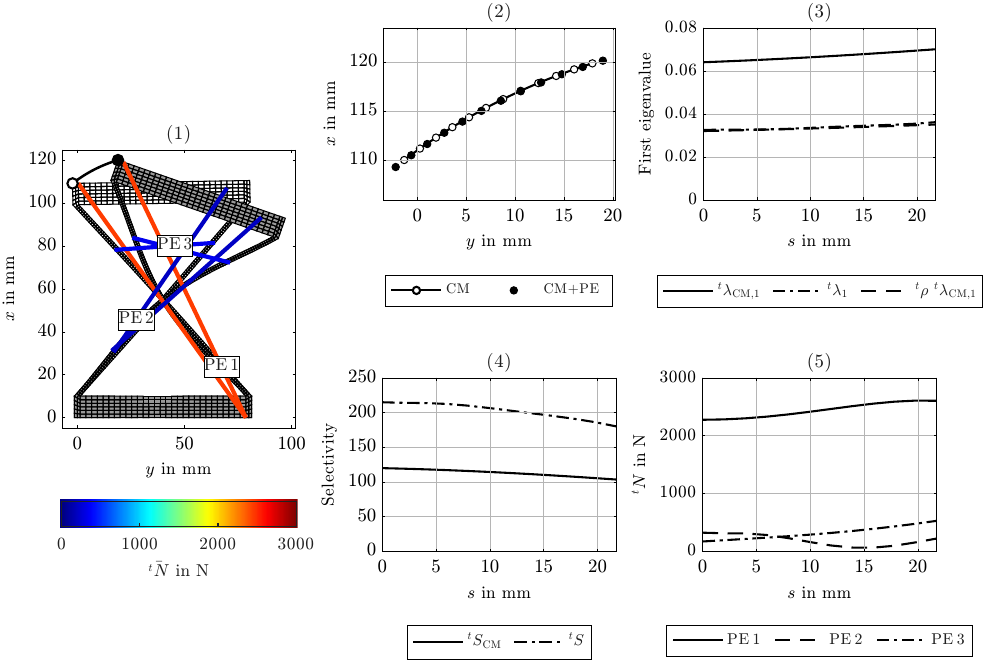}
    \caption{Optimization result of the cartwheel hinge with idealized pneumatic muscles: (1)~optimized PEs, colored according to their mean prestressing force $\bar{N}_j$; (2)~path of a node on the upper block without (CM) and with PEs (CM+PE); (3)~primary stiffness of the unprestressed hinge $^t\uplambda_{\mathrm{CM},1}$ and of the prestressed hinge $^t\uplambda_{1}$ as well as target value ${^t\uprho}\,{^t\uplambda_{\mathrm{CM},1}}$; (4)~selectivity of the unprestressed hinge $^tS_\mathrm{CM}$ and of the prestressed hinge $^tS$; (5)~prestressing forces of the PEs.}
    \label{fig:cartwheel_result_muscle}
\end{figure}

For the optimization with idealized pneumatic muscles, the same target value $^t\uprho=0.5$, the same tolerances, and $z_\mathrm{max}=3$ are used. Figure~\ref{fig:cartwheel_result_muscle} shows the result in the same representation as Fig.~\ref{fig:cartwheel_result}.

The optimization result comprises three PEs, see Fig.~\ref{fig:cartwheel_result_muscle}(1). As with the actuators without intrinsic stiffness, PE\,1 runs diagonally from the upper left corner of the upper block to the lower right corner of the lower block. PE\,2 runs from the left leaf spring below the connection point to the right side of the upper block, and PE\,3 connects the two leaf springs transversely above their connection point. As with the actuators without intrinsic stiffness, the path of the marked node deviates only slightly from the natural kinematics, see Fig.~\ref{fig:cartwheel_result_muscle}(2). The target curve of the primary stiffness is also achieved almost exactly over the entire deformation range, see Fig.~\ref{fig:cartwheel_result_muscle}(3), and the selectivity increases to the same extent, see Fig.~\ref{fig:cartwheel_result_muscle}(4).

As required for pneumatic muscles, the prestressing forces in Fig.~\ref{fig:cartwheel_result_muscle}(5) are tensile throughout. Again, PE\,1 carries the major part of the prestress, with a tensile force that increases from approximately 2300~N to 2600~N over the deformation. In contrast, the forces in PE\,2 and PE\,3 are small and remain below approximately 600~N. The corresponding coefficients are also listed in Table~\ref{tab:cartwheel_coefficients}. Here too, $r_j=0$ holds for all PEs, so that the coupling functions are satisfied exactly.

In both cases, slightly more PEs are required than in the linear approach in \cite{Mauser2020}, in which two PEs suffice for a single deformation state. Here, however, the entire deformation range is covered with the same PEs and coupled, continuous prestressing forces. The number of PEs can be reduced further by increasing the tolerance $\upepsilon_\uprho$ of the primary stiffness or the bound $R_\mathrm{max}$ of the modal forces, with larger deviations from the natural kinematics limiting the validity of the linearization, or by reducing the deformation range.


\subsection{Compliant Translational Joint}
\label{sec:translational}

\begin{figure}[htbp]
    \centering
    \includegraphics[width=0.7\textwidth]{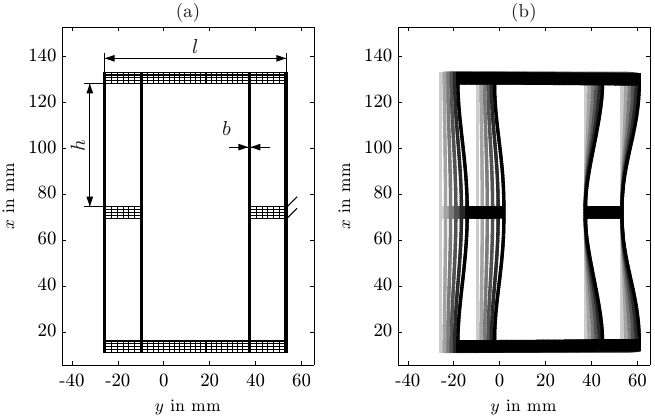}
    \caption{Compliant translational joint: (a)~geometry and FE mesh with the dimensions $b$, $h$, and $l$ and the clamped right inner block; (b)~natural kinematics, shown in six evenly distributed states from light (undeformed) to dark.}
    \label{fig:translational}
\end{figure}

The compliant translational joint consists of an upper and a lower block of length $l=80$~mm, which are connected by four parallel leaf springs of width $b=1$~mm, see Fig.~\ref{fig:translational}(a). At half their length, the two left and the two right leaf springs are each connected by an inner block; the right inner block is clamped. The free length of the leaf springs between an inner block and an outer block is $h=53.6$~mm. The structure is meshed with $n_\mathrm{E}=1\,360$ elements according to Section~\ref{sec:compliant_structure}; material parameters and thickness are listed in Table~\ref{tab:parameters}.

Figure~\ref{fig:translational}(b) shows the natural kinematics of the joint. The left inner block translates in the $y$-direction relative to the clamped right inner block, with the upper and lower blocks acting as intermediate bodies; the leaf springs deform in an S shape between the inner blocks and the outer blocks. The natural kinematics are calculated up to a displacement of the left inner block of $11.5$~mm. With the support points chosen as for the cartwheel hinge, $n_\mathrm{t}=12$ support points result. The optimization considers $n_\mathrm{C}=13\,294$ candidate PEs.

\begin{figure}[htbp]
    \centering
    \includegraphics[width=1.0\textwidth]{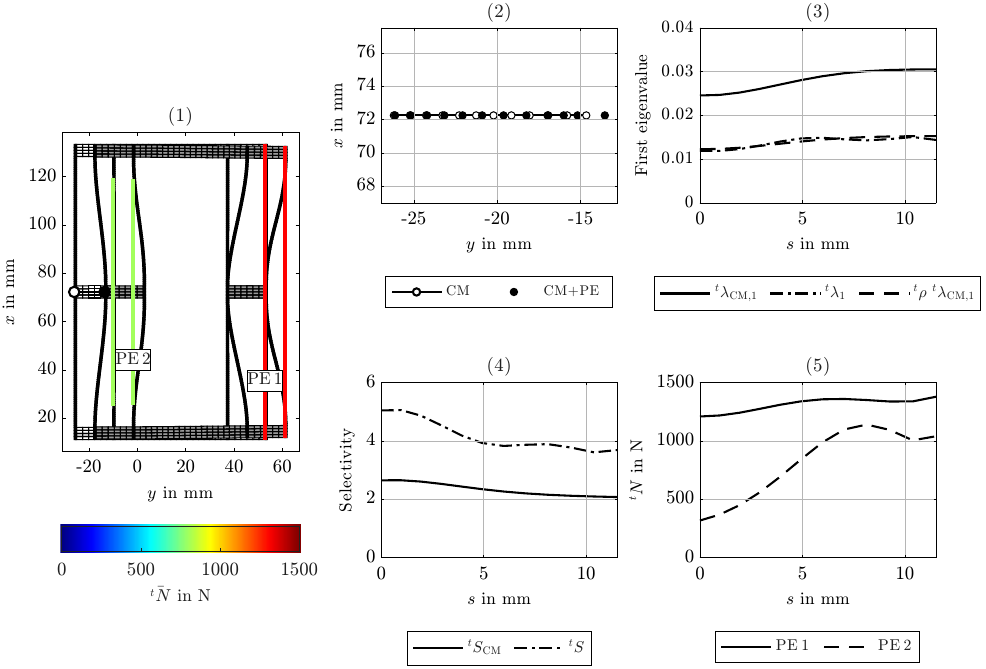}
    \caption{Optimization result of the translational joint with actuators without intrinsic stiffness: (1)~optimized PEs, colored according to their mean prestressing force $\bar{N}_j$; (2)~path of a node on the left inner block without (CM) and with PEs (CM+PE); (3)~primary stiffness of the unprestressed joint $^t\uplambda_{\mathrm{CM},1}$ and of the prestressed joint $^t\uplambda_{1}$ as well as target value ${^t\uprho}\,{^t\uplambda_{\mathrm{CM},1}}$; (4)~selectivity of the unprestressed joint $^tS_\mathrm{CM}$ and of the prestressed joint $^tS$; (5)~prestressing forces of the PEs.}
    \label{fig:translational_result}
\end{figure}

\begin{figure}[htbp]
    \centering
    \includegraphics[width=1.0\textwidth]{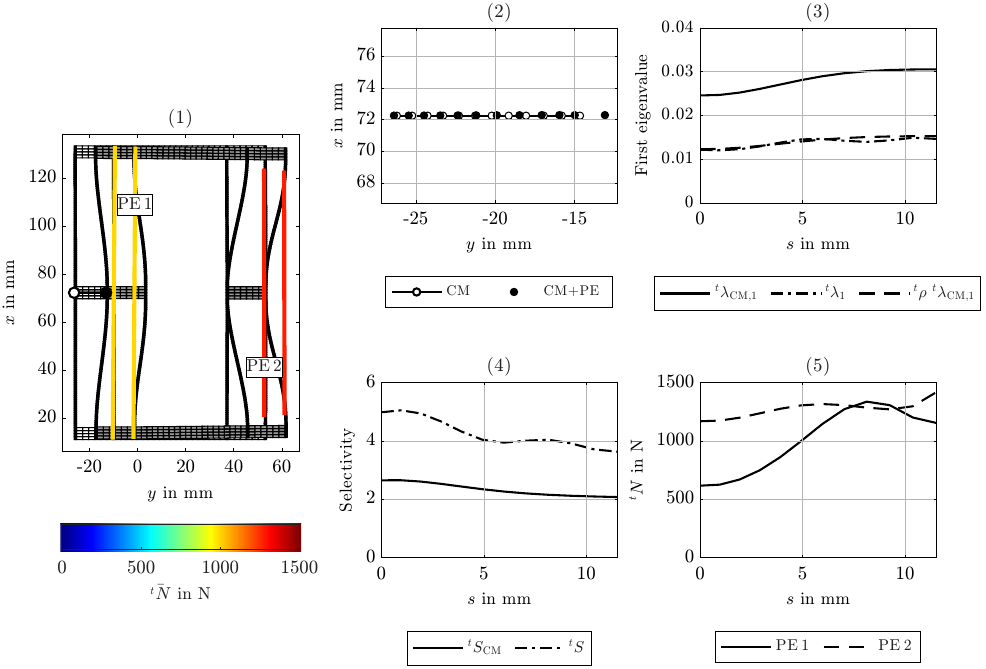}
    \caption{Optimization result of the translational joint with idealized pneumatic muscles: (1)~optimized PEs, colored according to their mean prestressing force $\bar{N}_j$; (2)~path of a node on the left inner block without (CM) and with PEs (CM+PE); (3)~primary stiffness of the unprestressed joint $^t\uplambda_{\mathrm{CM},1}$ and of the prestressed joint $^t\uplambda_{1}$ as well as target value ${^t\uprho}\,{^t\uplambda_{\mathrm{CM},1}}$; (4)~selectivity of the unprestressed joint $^tS_\mathrm{CM}$ and of the prestressed joint $^tS$; (5)~prestressing forces of the PEs.}
    \label{fig:translational_result_muscle}
\end{figure}

For the translational joint, the same parameters as for the cartwheel hinge are used; the number of PEs is limited to $z_\mathrm{max}=2$ for both the actuators without intrinsic stiffness and the idealized pneumatic muscles. Figures~\ref{fig:translational_result} and \ref{fig:translational_result_muscle} summarize the results in the same representation as for the cartwheel hinge.

With actuators without intrinsic stiffness, the optimization result comprises two PEs, see Fig.~\ref{fig:translational_result}(1). Both run parallel to the leaf springs: on the right side, PE\,1 connects the upper and the lower block and thus bridges the clamped inner block; on the left side, PE\,2 bridges the moving inner block and connects the two sections of the inner left leaf spring. The path of the marked node follows the natural kinematics with small deviations, see Fig.~\ref{fig:translational_result}(2). The primary stiffness of the prestressed joint follows the target curve over large parts of the deformation range, see Fig.~\ref{fig:translational_result}(3). The selectivity increases considerably compared with the unprestressed joint, see Fig.~\ref{fig:translational_result}(4).

Both PEs are under tension, although compressive forces would be permissible, see Fig.~\ref{fig:translational_result}(5). The force in PE\,1 increases slightly from approximately 1200~N to 1400~N over the deformation, that in PE\,2 from approximately 300~N to about 1100~N. The optimized coefficients of the coupling functions and the error variables are listed in Table~\ref{tab:translational_coefficients}. For both PEs, $r_j=0$ holds, i.e., the prestressing forces follow the coupling functions exactly at all support points.

With idealized pneumatic muscles, a solution with two PEs running parallel to the leaf springs is obtained as well, see Fig.~\ref{fig:translational_result_muscle}(1). On the left side, PE\,1 connects the upper and the lower block and thus bridges the moving inner block; on the right side, PE\,2 bridges the clamped inner block. Path, primary stiffness, and selectivity behave as with the actuators without intrinsic stiffness, see Fig.~\ref{fig:translational_result_muscle}(2) to (4). The prestressing forces are tensile throughout, see Fig.~\ref{fig:translational_result_muscle}(5). The force in PE\,1 increases from approximately 600~N to about 1300~N and decreases slightly towards the end of the deformation range; that in PE\,2 increases from approximately 1200~N to 1400~N. The corresponding coefficients are also listed in Table~\ref{tab:translational_coefficients}; here too, $r_j=0$ holds for both PEs.

\begin{table}[htbp]
\centering
\caption{Coefficients of the coupling functions and error variables of the optimized PEs of the translational joint.}
\label{tab:translational_coefficients}
\begin{tabular}{@{}lrrrrr@{}}
\toprule
PE & $a_j$ in N/mm$^3$ & $b_j$ in N/mm$^2$ & $c_j$ in N/mm & $^0N_j$ in N & $r_j$ in N \\
\midrule
\multicolumn{6}{@{}l}{\textit{Actuators without intrinsic stiffness} ($z_\mathrm{max}=2$)}\\
PE\,1 & -449.79 & -1\,025.95 & -702.02 & 1\,209.51 & 0 \\
PE\,2 & -41\,362.47 & -36\,986.60 & -9\,854.65 & 317.90 & 0 \\
\addlinespace
\multicolumn{6}{@{}l}{\textit{Idealized pneumatic muscles} ($z_\mathrm{max}=2$)}\\
PE\,1 & -46\,024.66 & -38\,869.98 & -9\,518.39 & 616.38 & 0 \\
PE\,2 & -895.62 & -1\,671.74 & -893.88 & 1\,168.55 & 0 \\
\bottomrule
\end{tabular}
\end{table}

With a selectivity of approximately 2 to 3 in the unprestressed state, the translational joint is considerably less selective than the cartwheel hinge. Nevertheless, the approach yields solutions for both actuator types that largely meet the required primary stiffness and increase the selectivity.

For the translational joint, too, slightly more PEs are required than in the linear approach in \cite{Mauser2022}, in which one PE suffices for a single deformation state, whereas here, again, the entire deformation range is covered with the same PEs and coupled, continuous prestressing forces.

\FloatBarrier

\section{Verification}
\label{sec:verification}

To verify the results independently of the in-house implementation, the translational joints from Section~\ref{sec:translational} with the optimized PEs of both actuator types are recalculated in the commercial FE software Abaqus \cite{Abaqus}.

Geometry, mesh, and support conditions correspond to the model from Section~\ref{sec:translational}. Eight-node elements with quadratic shape functions and full integration in the plane stress state are used. The material is again described by a compressible neo-Hookean material law. In Abaqus, the compressible neo-Hookean material law implemented there is used, which is comparable to the formulation according to \cite{Simo1998a}. The parameters $C_{10}=40\,385$~MPa and $D_1=1.143\cdot10^{-5}$~MPa$^{-1}$ are determined from the Lamé constants in Table~\ref{tab:parameters}.

The PEs are modeled as two-node connector elements between the same nodes as in the in-house model. These connector elements transmit only axial forces. For the actuators without intrinsic stiffness, the optimized prestressing force $^tN_j$ of the corresponding support point is applied as an axial force in each load step; the connector element has no stiffness of its own. For the pneumatic muscles, the connector element additionally receives the axial stiffness $^tk_j$ according to Eq.~\eqref{eq:PM_stiffness}.

The deformation along the natural kinematics is generated by a shear traction $\uptau_\mathrm{CM}$ in the $y$-direction on the surface of the left inner block; the calculation is geometrically nonlinear. For the unprestressed joint, $\uptau_\mathrm{CM}$ is chosen such that the left inner block reaches the displacement at the end of the optimized deformation range. The load is applied in $n_\mathrm{t}$ steps, so that each step corresponds to a support point of the optimization. Since the prestressing forces depend on the deformation via the coupling function, they are increased simultaneously with the external load; in each step, the prestressing force of the corresponding support point acts.

\begin{figure}[htbp]
    \centering
    \includegraphics[width=\textwidth, trim=18 104 12 25, clip]{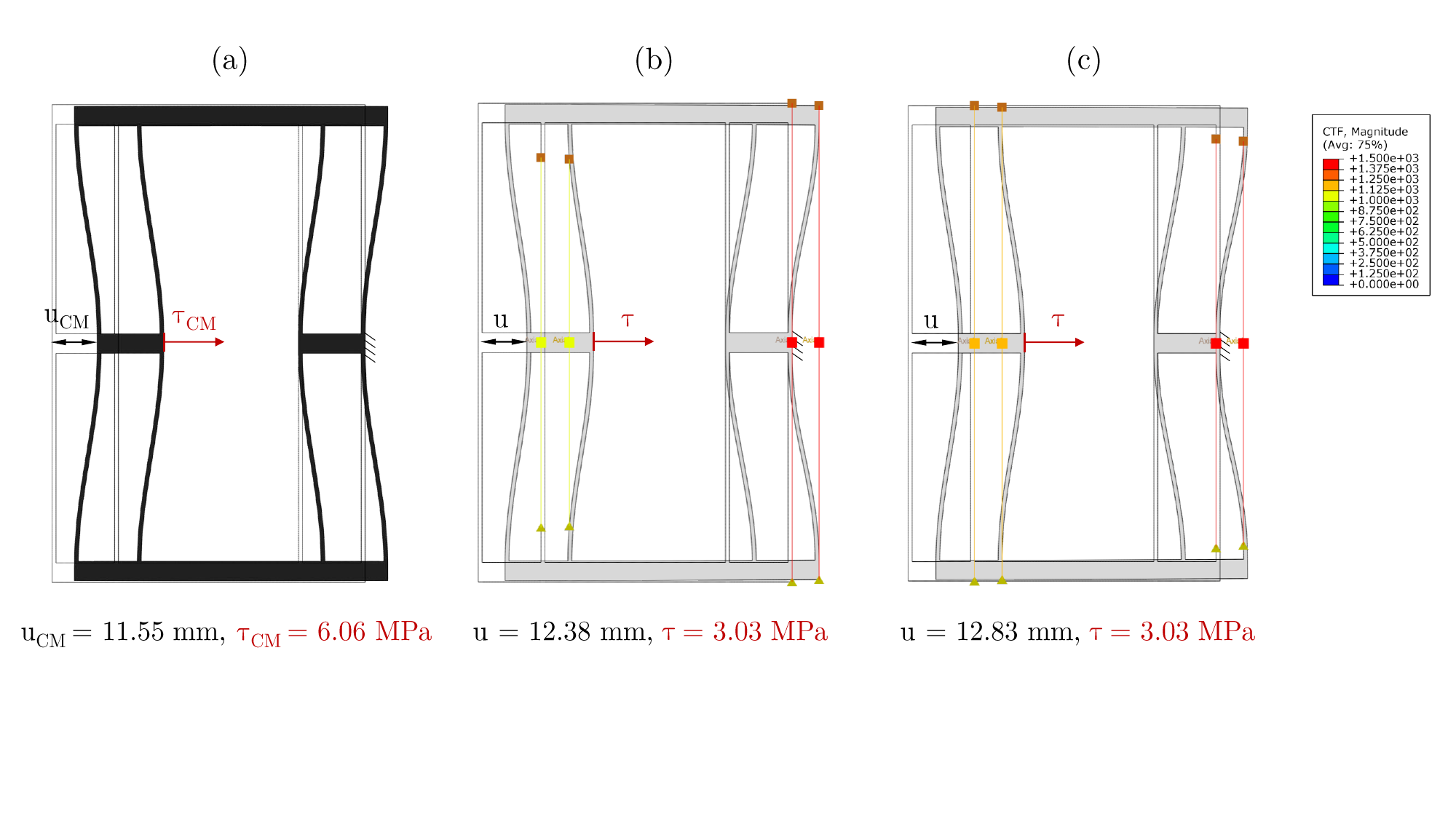}
    \caption{Verification with Abaqus for the translational joint: (a)~unprestressed joint under the shear traction $\uptau_\mathrm{CM}$; (b)~prestressed joint with actuators without intrinsic stiffness under the shear traction $\uptau=\uptau_\mathrm{CM}/2$; (c)~prestressed joint with idealized pneumatic muscles under the shear traction $\uptau=\uptau_\mathrm{CM}/2$.}
    \label{fig:verification}
\end{figure}

If the primary stiffness is halved by the prestress, the prestressed joint must reach the same displacement under half the shear traction $\uptau=\uptau_\mathrm{CM}/2$ as the unprestressed joint under $\uptau_\mathrm{CM}$. Figure~\ref{fig:verification} shows the final states. Under $\uptau_\mathrm{CM}=6.06$~MPa, the unprestressed joint reaches a displacement of $u_\mathrm{CM}=11.55$~mm. Under half the shear traction $\uptau=3.03$~MPa, the prestressed joints are displaced by $u=12.38$~mm with actuators without intrinsic stiffness and by $u=12.83$~mm with pneumatic muscles, i.e., by approximately 7\,\% and 11\,\% more, respectively. The prestressed joints are thus slightly more compliant than prescribed, which is consistent with the slight undershooting of the target stiffness in the latter part of the deformation range in Figs.~\ref{fig:translational_result}(3) and \ref{fig:translational_result_muscle}(3). The halving of the stiffness is thus approximately confirmed by the independent model.

\section{Conclusion}
\label{sec:conclusion}

This paper presents a method for adjusting the stiffness of CMs under large deformations by active PEs, in which the positions of the PEs and their prestressing forces are optimized over the entire deformation range. The prestressing forces are coupled via a function of the change in length of each PE, so that every actuator follows a continuous force curve, and the number of PEs is limited explicitly. To the best of the authors' knowledge, no such approach has been reported in the literature so far. Although the CM is geometrically and materially nonlinear, the effect of the prestress at each support point can be approximated well by a linearization. This yields a mixed-integer linear optimization problem that is straightforward to solve, and the nonlinear verification shows that the prescribed stiffness is nevertheless achieved closely.
 
For a cartwheel hinge and a compliant translational joint, the stiffness along the motion was halved with two to three PEs. The selectivity increases in all cases, and a verification with Abaqus approximately confirms the stiffness reduction. In all examples, the prestressing forces follow the coupling functions exactly, so that each PE can be realized by a single actuator with a continuous force curve. Thus, only slightly more PEs are required than in linear approaches that consider a single deformation state, although the entire deformation range is covered.
 
The study is theoretical and uses idealized actuator models. Future work should consider the minimum pressure, hysteresis, and connectors of real pneumatic muscles, adapt the candidate PEs to the dimensions of available actuators, and validate the approach experimentally. Furthermore, the computation time of the mixed-integer optimization increases strongly with the number of candidates, so that strategies for preselecting candidates are of interest for larger CMs.

\section*{Acknowledgements}

Funded by the Deutsche Forschungsgemeinschaft (DFG, German Research Foundation) – A-posteriori Anpassung der Steifigkeit Nachgiebiger Mechanismen unter Berücksichtigung
geometrischer Nichtlinearitäten (project number HA 7893/6-2).

The authors gratefully acknowledge the computing time made available to them on the high-performance computer at the NHR Center of TU Dresden. This center is jointly supported by the Federal Ministry of Research, Technology and Space of Germany and the state governments participating in the NHR (www.nhr-verein.de/unsere-partner).

\section*{Declaration of generative AI and AI-assisted technologies in the writing process}
During the preparation of this work, the authors used Claude (Anthropic) to revise the manuscript text. After using this tool, the authors reviewed and edited the content as needed and take full responsibility for the content of the published article.

\bibliographystyle{unsrt}
\bibliography{Vorspannung_aktiv,manual}

@inproceedings{Kota1999,
	address = {Newport Beach, CA},
	title = {Design of compliant mechanisms: applications to {MEMS}},
	shorttitle = {Design of compliant mechanisms},
	url = {http://proceedings.spiedigitallibrary.org/proceeding.aspx?articleid=982825},
	doi = {10.1117/12.354294},
	language = {en},
	urldate = {2020-05-19},
	booktitle = {Proceedings {Volume} 3673, {Smart} {Structures} and {Materials} 1999: {Smart} {Electronics} and {MEMS}},
	author = {Kota, S.},
	editor = {Varadan, V. K.},
	year = {1999},
	pages = {45--54},
}

@article{Hasse2009,
	title = {Design of compliant mechanisms with selective compliance},
	volume = {18},
	issn = {0964-1726, 1361-665X},
	doi = {10.1088/0964-1726/18/11/115016},
	language = {en},
	number = {11},
	urldate = {2020-05-19},
	journal = {Smart Materials and Structures},
	author = {Hasse, A. and Campanile, L. F.},
	year = {2009},
	pages = {115016},
}

@article{DaSilva2020,
	title = {Topology optimization of compliant mechanisms considering stress constraints, manufacturing uncertainty and geometric nonlinearity},
	volume = {365},
	issn = {00457825},
	url = {https://linkinghub.elsevier.com/retrieve/pii/S0045782520301559},
	doi = {10.1016/j.cma.2020.112972},
	language = {en},
	urldate = {2020-11-10},
	journal = {Computer Methods in Applied Mechanics and Engineering},
	author = {da Silva, G. A. and Beck, A. T. and Sigmund, O.},
	year = {2020},
	pages = {112972},
}

@article{Kota2005,
	title = {Design and {Application} of {Compliant} {Mechanisms} for {Surgical} {Tools}},
	volume = {127},
	issn = {0148-0731, 1528-8951},
	url = {https://asmedigitalcollection.asme.org/biomechanical/article/127/6/981/465725/Design-and-Application-of-Compliant-Mechanisms-for},
	doi = {10.1115/1.2056561},
	language = {en},
	number = {6},
	urldate = {2020-11-10},
	journal = {Journal of Biomechanical Engineering},
	author = {Kota, S. and Lu, K.-J. and Kreiner, Z. and Trease, B. and Arenas, J. and Geiger, J.},
	year = {2005},
	pages = {981--989},
}

@article{Howell1994,
	title = {A {Method} for the {Design} of {Compliant} {Mechanisms} {With} {Small}-{Length} {Flexural} {Pivots}},
	volume = {116},
	issn = {1050-0472},
	url = {10.1115/1.2919359},
	doi = {10.1115/1.2919359},
	number = {1},
	urldate = {2021-01-26},
	journal = {Journal of Mechanical Design},
	author = {Howell, L. L. and Midha, A.},
	year = {1994},
	pages = {280--290},
}

@article{Kirmse2021,
	title = {Synthesis of compliant mechanisms with selective compliance – {An} advanced procedure},
	volume = {157},
	issn = {0094-114X},
	doi = {10.1016/j.mechmachtheory.2020.104184},
	journal = {Mechanism and Machine Theory},
	author = {Kirmse, S. and Campanile, L. F. and Hasse, A.},
	year = {2021},
	pages = {104184},
}

@article{Seltmann2023b,
	title = {Topology-optimization based design of multi-degree-of-freedom compliant mechanisms (mechanisms with multiple pseudo-mobility)},
	volume = {34},
	doi = {10.1177/1045389X221111535},
	number = {5},
	urldate = {2022-02-03},
	journal = {Journal of Intelligent Material Systems and Structures},
	author = {Seltmann, S. and Campanile, L. F. and Hasse, A.},
	year = {2023},
	pages = {609--628},
}

@article{Sevak1975,
	title = {Optimal {Synthesis} of {Flexible} {Link} {Mechanisms} with {Large} {Static} {Deflections}},
	volume = {97},
	issn = {0022-0817},
	url = {https://asmedigitalcollection.asme.org/manufacturingscience/article/97/2/520/427960/Optimal-Synthesis-of-Flexible-Link-Mechanisms-with},
	doi = {10.1115/1.3438614},
	language = {en},
	number = {2},
	urldate = {2022-12-07},
	journal = {Journal of Engineering for Industry},
	author = {Sevak, N. M. and McLarnan, C. W.},
	year = {1975},
	pages = {520--526},
}

@article{Campello2003,
	title = {A triangular finite shell element based on a fully nonlinear shell formulation},
	volume = {31},
	issn = {0178-7675, 1432-0924},
	url = {http://link.springer.com/10.1007/s00466-003-0458-8},
	doi = {10.1007/s00466-003-0458-8},
	language = {en},
	number = {6},
	urldate = {2023-02-28},
	journal = {Computational Mechanics},
	author = {Campello, E. M. B. and Pimenta, P. M. and Wriggers, P.},
	year = {2003},
	pages = {505--518},
}

@article{Campanile2022,
	title = {Accuracy and precision: {A} new view on kinematic assessment of solid-state hinges and compliant mechanisms},
	volume = {33},
	shorttitle = {Accuracy and precision},
	url = {http://journals.sagepub.com/doi/10.1177/1045389X211064323},
	doi = {10.1177/1045389X211064323},
	language = {en},
	number = {13},
	urldate = {2023-03-02},
	journal = {Journal of Intelligent Material Systems and Structures},
	author = {Campanile, L. F. and Kirmse, S. and Hasse, A.},
	year = {2022},
	pages = {1743--1748},
}

@article{Hasse2020,
	title = {Poisson {Induced} {Bending} {Actuator} for {Soft} {Robotic} {Systems}},
	volume = {7},
	issn = {2169-5172, 2169-5180},
	url = {https://www.liebertpub.com/doi/10.1089/soro.2018.0163},
	doi = {10.1089/soro.2018.0163},
	language = {en},
	number = {2},
	urldate = {2023-05-26},
	journal = {Soft Robotics},
	author = {Hasse, A. and Mauser, K.},
	year = {2020},
	pages = {155--167},
}

@article{Troeger1962,
	title = {Considerations in the {Application} of {Flexural} {Pivots}},
	volume = {17},
	number = {4},
	journal = {Automatic Control},
	author = {Troeger, H.},
	year = {1962},
	pages = {41--46},
}

@book{Bathe2002,
	address = {Berlin Heidelberg},
	edition = {2},
	title = {Finite-{Elemente}-{Methoden}},
	isbn = {978-3-540-66806-0},
	publisher = {Springer},
	author = {Bathe, K.-J.},
	year = {2002},
}

@incollection{Simo1998a,
	address = {New York},
	edition = {1},
	title = {A simple model of hyperelastic response},
	volume = {7},
	isbn = {978-0-387-97520-7},
	booktitle = {Computational {Inelasticity}},
	publisher = {Springer},
	author = {Simo, J. C. and Hughes, T.J.R.},
	year = {1998},
	pages = {258--259},
}

@article{Mauser2020,
	title = {How to prestress compliant mechanisms for a targeted stiffness adjustment},
	volume = {29},
	issn = {0964-1726, 1361-665X},
	url = {https://iopscience.iop.org/article/10.1088/1361-665X/ab9237},
	doi = {10.1088/1361-665X/ab9237},
	language = {en},
	number = {8},
	urldate = {2025-03-20},
	journal = {Smart Materials and Structures},
	author = {Mauser, K. and Hasse, A.},
	year = {2020},
	pages = {085021},
}

@article{Mauser2022,
	title = {Design and control of actively prestressed compliant mechanisms for variable stiffness actuators},
	volume = {33},
	issn = {1045-389X, 1530-8138},
	url = {https://journals.sagepub.com/doi/10.1177/1045389X221085656},
	doi = {10.1177/1045389X221085656},
	language = {en},
	number = {19},
	urldate = {2025-03-20},
	journal = {Journal of Intelligent Material Systems and Structures},
	author = {Mauser, K. and Sjarov, M. and Nowak, A. and Campanile, L. F. and Hasse, A.},
	year = {2022},
	pages = {2422--2439},
}

@book{Przemieniecki1968,
	address = {New York},
	title = {Theory of {Matrix} {Structural} {Analysis}},
	language = {en},
	publisher = {McGraw-Hill},
	author = {Przemieniecki, J. S.},
	year = {1968},
}

@book{Howell2001b,
	address = {New York},
	title = {Compliant mechanisms},
	isbn = {978-0-471-38478-6},
	language = {en},
	publisher = {John Wiley \& Sons},
	author = {Howell, L. L.},
	year = {2001},
}

@article{Ham2009b,
	title = {Compliant actuator designs},
	volume = {16},
	copyright = {https://ieeexplore.ieee.org/Xplorehelp/downloads/license-information/IEEE.html},
	issn = {1070-9932},
	url = {http://ieeexplore.ieee.org/document/5233419/},
	doi = {10.1109/MRA.2009.933629},
	language = {en},
	number = {3},
	urldate = {2025-03-20},
	journal = {IEEE Robotics \& Automation Magazine},
	author = {Ham, R. Van and Sugar, T. and Vanderborght, B. and Hollander, K. and Lefeber, D.},
	year = {2009},
	pages = {81--94},
}

@article{Zhao2017,
	title = {Design of a stiffness-adjustable compliant linear-motion mechanism},
	volume = {48},
	issn = {01416359},
	url = {https://linkinghub.elsevier.com/retrieve/pii/S0141635916304494},
	doi = {10.1016/j.precisioneng.2016.12.013},
	language = {en},
	urldate = {2025-03-20},
	journal = {Precision Engineering},
	author = {Zhao, H. and Han, D. and Zhang, L. and Bi, S.},
	year = {2017},
	pages = {305--314},
}

@inproceedings{Seltmann2025a,
	address = {Linz, Austria},
	title = {Stiffness {Adjustment} of {Compliant} {Mechanisms} via {Prestress} {Considering} {Large} {Deformations}},
	url = {https://www.eccomasproceedia.org/conferences/thematic-conferences/smart-2025/13664},
	doi = {10.7712/150125.13664.205005},
	language = {en},
	urldate = {2026-10-09},
	booktitle = {Proc. {XI} {ECCOMAS} {Thematic} {Conference} on {Smart} {Structures} and {Materials} ({SMART} 2025)},
	author = {Seltmann, S. and Hasse, A.},
	year = {2025},
	pages = {620--631},
}

@article{Bilancia2020a,
	title = {Zero {Torque} {Compliant} {Mechanisms} {Employing} {Pre}-buckled {Beams}},
	volume = {142},
	issn = {1050-0472, 1528-9001},
	url = {https://asmedigitalcollection.asme.org/mechanicaldesign/article/doi/10.1115/1.4046810/1082226/Zero-Torque-Compliant-Mechanisms-Employing},
	doi = {10.1115/1.4046810},
	language = {en},
	number = {11},
	urldate = {2026-10-26},
	journal = {Journal of Mechanical Design},
	author = {Bilancia, P. and Smith, S. P. and Berselli, G. and Magleby, S. P. and Howell, L. L.},
	year = {2020},
	pages = {113301},
}

@article{Hoetmer2010,
	title = {Negative {Stiffness} {Building} {Blocks} for {Statically} {Balanced} {Compliant} {Mechanisms}: {Design} and {Testing}},
	volume = {2},
	issn = {1942-4302, 1942-4310},
	shorttitle = {Negative {Stiffness} {Building} {Blocks} for {Statically} {Balanced} {Compliant} {Mechanisms}},
	url = {https://asmedigitalcollection.asme.org/mechanismsrobotics/article/doi/10.1115/1.4002247/468285/Negative-Stiffness-Building-Blocks-for-Statically},
	doi = {10.1115/1.4002247},
	language = {en},
	number = {4},
	urldate = {2026-10-26},
	journal = {Journal of Mechanisms and Robotics},
	author = {Hoetmer, K. and Woo, G. and Kim, C. and Herder, J.},
	year = {2010},
	pages = {041007},
}

@article{DeLaat2016,
	title = {A review on \textit{in situ} stiffness adjustment methods in {MEMS}},
	volume = {26},
	issn = {0960-1317, 1361-6439},
	url = {https://iopscience.iop.org/article/10.1088/0960-1317/26/6/063001},
	doi = {10.1088/0960-1317/26/6/063001},
	language = {en},
	number = {6},
	urldate = {2026-10-26},
	journal = {Journal of Micromechanics and Microengineering},
	author = {de Laat, M. L. C. and P\{{\textbackslash}'e\}rez Garza, H. H. and Herder, J. L. and Ghatkesar, M. K.},
	year = {2016},
	pages = {063001},
}

@article{Pellegrino1990,
	title = {Analysis of prestressed mechanisms},
	volume = {26},
	copyright = {https://www.elsevier.com/tdm/userlicense/1.0/},
	issn = {00207683},
	url = {https://linkinghub.elsevier.com/retrieve/pii/0020768390900827},
	doi = {10.1016/0020-7683(90)90082-7},
	language = {en},
	number = {12},
	urldate = {2026-10-26},
	journal = {International Journal of Solids and Structures},
	author = {Pellegrino, S.},
	year = {1990},
	pages = {1329--1350},
}

@article{Wang2018b,
	title = {Design and modeling of constant-force mechanisms: {A} survey},
	volume = {119},
	issn = {0094114X},
	shorttitle = {Design and modeling of constant-force mechanisms},
	url = {https://linkinghub.elsevier.com/retrieve/pii/S0094114X17302525},
	doi = {10.1016/j.mechmachtheory.2017.08.017},
	language = {en},
	urldate = {2026-10-26},
	journal = {Mechanism and Machine Theory},
	author = {Wang, P. and Xu, Q.},
	year = {2018},
	pages = {1--21},
}

@article{Wolf2016,
	title = {Variable {Stiffness} {Actuators}: {Review} on {Design} and {Components}},
	volume = {21},
	copyright = {https://ieeexplore.ieee.org/Xplorehelp/downloads/license-information/IEEE.html},
	issn = {1083-4435, 1941-014X},
	shorttitle = {Variable {Stiffness} {Actuators}},
	url = {http://ieeexplore.ieee.org/document/7330025/},
	doi = {10.1109/TMECH.2015.2501019},
	language = {en},
	number = {5},
	urldate = {2026-10-26},
	journal = {IEEE/ASME Transactions on Mechatronics},
	author = {Wolf, S. and Grioli, G. and Eiberger, O. and Friedl, W. and Grebenstein, M. and H{\"o}ppner, H. and Burdet, E. and Caldwell, D. G. and Carloni, R. and Catalano, M. G. and Lefeber, D. and Stramigioli, S. and Tsagarakis, N. and Van Damme, M. and Van Ham, R. and Vanderborght, B. and Visser, L. C. and Bicchi, A. and Albu-Sch{\"a}ffer, A.},
	year = {2016},
	pages = {2418--2430},
}

@article{AmoozandehNobaveh2024,
	title = {Compliant variable negative to zero to positive stiffness twisting elements},
	volume = {196},
	issn = {0094114X},
	url = {https://linkinghub.elsevier.com/retrieve/pii/S0094114X24000259},
	doi = {10.1016/j.mechmachtheory.2024.105607},
	language = {en},
	urldate = {2026-11-03},
	journal = {Mechanism and Machine Theory},
	author = {Amoozandeh Nobaveh, A. and Herder, J. L. and Radaelli, G.},
	year = {2024},
	pages = {105607},
}

@article{Manti2016,
	title = {Stiffening in {Soft} {Robotics}: {A} {Review} of the {State} of the {Art}},
	volume = {23},
	copyright = {https://ieeexplore.ieee.org/Xplorehelp/downloads/license-information/IEEE.html},
	issn = {1070-9932},
	shorttitle = {Stiffening in {Soft} {Robotics}},
	url = {http://ieeexplore.ieee.org/document/7565718/},
	doi = {10.1109/MRA.2016.2582718},
	language = {en},
	number = {3},
	urldate = {2026-11-03},
	journal = {IEEE Robotics \& Automation Magazine},
	author = {Manti, M. and Cacucciolo, V. and Cianchetti, M.},
	year = {2016},
	pages = {93--106},
}

@article{Bicchi2004,
	title = {Fast and ``{Soft}-{Arm}'' {Tactics}},
	volume = {11},
	copyright = {https://ieeexplore.ieee.org/Xplorehelp/downloads/license-information/IEEE.html},
	issn = {1070-9932},
	url = {http://ieeexplore.ieee.org/document/1310939/},
	doi = {10.1109/MRA.2004.1310939},
	language = {en},
	number = {2},
	urldate = {2026-11-03},
	journal = {IEEE Robotics \& Automation Magazine},
	author = {Bicchi, A. and Tonietti, G.},
	year = {2004},
	pages = {22--33},
}

@article{Merriam2015,
	title = {Non-dimensional approach for static balancing of rotational flexures},
	volume = {84},
	issn = {0094114X},
	url = {https://linkinghub.elsevier.com/retrieve/pii/S0094114X1400247X},
	doi = {10.1016/j.mechmachtheory.2014.10.006},
	language = {en},
	urldate = {2026-11-03},
	journal = {Mechanism and Machine Theory},
	author = {Merriam, E. G. and Howell, L. L.},
	year = {2015},
	pages = {90--98},
}

@article{Tondu2012,
	title = {Modelling of the {McKibben} artificial muscle: {A} review},
	volume = {23},
	issn = {1045-389X, 1530-8138},
	shorttitle = {Modelling of the {McKibben} artificial muscle},
	url = {https://journals.sagepub.com/doi/10.1177/1045389X11435435},
	doi = {10.1177/1045389X11435435},
	language = {en},
	number = {3},
	urldate = {2026-11-03},
	journal = {Journal of Intelligent Material Systems and Structures},
	author = {Tondu, B.},
	year = {2012},
	pages = {225--253},
}

@article{Chou1996,
	title = {Measurement and modeling of {McKibben} pneumatic artificial muscles},
	volume = {12},
	copyright = {https://ieeexplore.ieee.org/Xplorehelp/downloads/license-information/IEEE.html},
	issn = {1042296X},
	url = {http://ieeexplore.ieee.org/document/481753/},
	doi = {10.1109/70.481753},
	number = {1},
	urldate = {2026-11-09},
	journal = {IEEE Transactions on Robotics and Automation},
	author = {Chou, C.-P. and Hannaford, B.},
	year = {1996},
	pages = {90--102},
}

@article{Seltmann2025b,
	title = {Nonlinear {Synthesis} of {Compliant} {Mechanisms} {With} {Selective} {Compliance}},
	volume = {126},
	issn = {0029-5981, 1097-0207},
	url = {https://onlinelibrary.wiley.com/doi/10.1002/nme.70084},
	doi = {10.1002/nme.70084},
	language = {en},
	number = {14},
	urldate = {2026-11-12},
	journal = {International Journal for Numerical Methods in Engineering},
	author = {Seltmann, S. and Hasse, A.},
	year = {2025},
	pages = {e70084},
}

@article{Nitzsche2012a,
	title = {The use of smart structures in the realization of effective semi-active {Control} systems for vibration reduction},
	volume = {34},
	issn = {1678-5878},
	url = {http://www.scielo.br/scielo.php?script=sci_arttext&pid=S1678-58782012000500005&lng=en&nrm=iso&tlng=en},
	doi = {10.1590/S1678-58782012000500005},
	language = {en},
	urldate = {2026-11-25},
	journal = {Journal of the Brazilian Society of Mechanical Sciences and Engineering},
	author = {Nitzsche, F.},
	year = {2012},
	pages = {371--377},
}

@article{Nowak2021,
	title = {Vibration reduction by stiffness modulation – {A} theoretical study},
	volume = {501},
	issn = {0022460X},
	url = {https://linkinghub.elsevier.com/retrieve/pii/S0022460X21001127},
	doi = {10.1016/j.jsv.2021.116040},
	language = {en},
	urldate = {2024-07-26},
	journal = {Journal of Sound and Vibration},
	author = {Nowak, A. and Campanile, L. F. and Hasse, A.},
	year = {2021},
	pages = {116040},
}

@manual{MATLAB_intlinprog,
  title        = {Optimization Toolbox: intlinprog -- Mixed-integer linear programming (MILP)},
  author       = {{The MathWorks, Inc.}},
  organization = {The MathWorks, Inc.},
  address      = {Natick, Massachusetts, United States},
  year         = {2024},
  note         = {MATLAB R2024b},
  url          = {https://www.mathworks.com/help/optim/ug/intlinprog.html}
}

@manual{Abaqus,
  title        = {Abaqus Analysis User's Guide},
  author       = {{Dassault Syst\`{e}mes Simulia Corp.}},
  organization = {Dassault Syst\`{e}mes Simulia Corp.},
  address      = {Johnston, Rhode Island, United States},
  year         = {2022},
  note         = {Abaqus 2022}
}

\end{document}